\documentclass[11pt,a4paper]{article}
\usepackage{authblk}
\usepackage[utf8]{inputenc}
\usepackage[round]{natbib}
\usepackage[pdftex]{graphicx}
\usepackage{amsmath,amsthm,amsfonts}
\usepackage{lscape}   
\usepackage{rotating}
\usepackage{rotfloat}
\usepackage{multirow}
\usepackage{booktabs}
\usepackage{ctable}
\usepackage{threeparttable}
\usepackage{booktabs}
\usepackage{framed}
\usepackage{color}
\usepackage[colorlinks=true,linkcolor=blue,allcolors=blue]{hyperref}
\renewcommand{\baselinestretch}{1.3}
\usepackage{soul}
\usepackage{longtable} % Tabelas que ocupam várias páginas
\usepackage{booktabs}  % \toprule, \midrule, \bottomrule, \cmidrule
\usepackage{multirow}  % Células que ocupam várias linhas
\usepackage{graphicx}  %
\usepackage{subcaption}
\newtheorem{definition}{Definition}
\newtheorem{proposition}{Proposition}
\newcounter{boxstep}

\title{Causal Inference for Functional Data Using Wavelet Transforms: Real-Time Estimation and Simultaneous Confidence Bands}

\usepackage{authblk}

\author[1]{Moisés Augusto Farias da Silva}
\author[1]{Alex Rodrigo dos Santos Sousa}
\author[2]{Marcelo Magalhães Taddeo}

\affil[1]{Department of Statistics, Universidade Estadual de Campinas (UNICAMP), Brazil}
\affil[2]{Department of Statistics, Universidade Federal da Bahia (UFBA), Brazil}
\date{} 

\begin{document}

\maketitle

\vspace{-1.0cm}
\begin{abstract}

This work proposes a methodology for causal inference with functional data, focusing on the estimation of average treatment effects over time. Traditional smoothing methods, such as B-splines, may have limited flexibility in capturing local irregularities, particularly in the presence of abrupt changes and narrow peaks. To address this limitation, we propose a wavelet-based smoothing framework implemented through the lifting scheme, in which the Functional Average Treatment Effect (FATE) is first estimated pointwise and subsequently smoothed. The framework accommodates both retrospective and real-time estimation, with the latter relying exclusively on information available up to each time point, thereby preserving temporal causality. We also introduce the Cumulative Functional Average Treatment Effect (CFATE) as a measure of the accumulated causal effect since treatment initiation and construct simultaneous confidence bands for both effects that can be updated as new observations become available. To support these developments, we introduce \texttt{rLifting}, an \texttt{R} package available on CRAN, featuring a unified C++ backend designed for computational efficiency and sequential processing through moving windows. Monte Carlo simulation studies indicate that wavelet smoothing generally improves estimation accuracy relative to unsmoothed estimators and outperforms spline-based approaches in most scenarios characterized by local irregularities. Although imposing temporal causality entails some loss of accuracy, the resulting estimators remain competitive, while temporal dependence in the errors may limit the benefits of smoothing. An application to data from the Low Carbon London experiment suggests that dynamic electricity tariffs reduced household electricity consumption over the study period, subject to the underlying causal identification assumptions. Overall, the proposed framework provides a flexible and computationally efficient approach to functional causal inference, accommodating local irregularities and supporting real-time estimation and uncertainty quantification in continuously evolving functional data streams.
 
\end{abstract}

%%%%%%%%%%%%%%%%%%%%%%%%%%%%%%%%%%%%%%%%%%%%
\section{Introduction}
%%%%%%%%%%%%%%%%%%%%%%%%%%%%%%%%%%%%%%%%%%%%

Recent advances in data storage and processing technologies have led to an increasing number of applications in which the sampling unit is represented not by a single cross-sectional observation, but by an entire trajectory over time.
This perspective is particularly relevant in the analysis of longitudinal and functional data \citep{diggle_analysis_2013, ramsay_functional_2005}.
In Functional Data Analysis (FDA), each sampling unit corresponds to at least one function, possibly accompanied by scalar covariates (or outcomes).
Measurements are typically collected with noise and on a discrete grid, so that basis expansions and regularization techniques are commonly employed to smooth or filter them \citep{ramsay_functional_2005}.

A question that may arise in this setting is how an intervention affects such trajectories.
For instance, suppose that a household either adopts or does not adopt an electricity tariff that varies according to the time of day, and its electricity consumption curve is monitored over time.
Our interest lies in estimating the Functional Average Treatment Effect (FATE), i.e., the curve describing, at each time point, the expected causal effect of the treatment (the dynamic tariff) on the outcome (the electricity consumption curve) \citep[see][]{ecker_causal_2024}.

The literature on causal inference for functional outcomes remains relatively limited \citep{belloni_program_2017, ecker_causal_2024, testa_doubly-robust_2025}.
\cite{ecker_causal_2024} estimate the \(\mathrm{FATE}\) through outcome regression and construct simultaneous confidence bands, assuming Gaussian errors and continuously differentiable potential outcome trajectories.
\cite{testa_doubly-robust_2025} propose a doubly robust estimator, whose guarantees require trajectories that are H\"older continuous in expectation.
In their applications, both smooth each trajectory with spline bases before estimation.

The uniform regularity (see Definition \ref{def:regularidade}) assumed by these approaches may not describe a treatment effect with jumps or narrow peaks, and irregular mean functions of unknown regularity arise, for instance, in energy and medical applications \citep{golovkine_adaptive_2025}.
Moreover, choosing the amount of smoothing for each trajectory on its own ignores the information in the other sampling units, which generally yields suboptimal rates for estimating a mean function \citep{golovkine_adaptive_2025}.
When the smoothing level is chosen for the individual curves, the estimated effect may be oversmoothed, since the resulting bias is not reduced by averaging across units.
Finally, smoothing over the entire domain uses future observations to represent past time points, a phenomenon we refer to as temporal leakage (see Definition \ref{def:vazamento}).

To address these limitations, we first estimate the \(\mathrm{FATE}\) at each time point from the observed outcomes and then apply wavelet thresholding to the resulting curve, whose noise has already been reduced by averaging across sampling units.
Wavelet transforms can preserve localized features \citep{vidakovic_statistical_1999, donoho_ideal_1994} and, implemented through the lifting scheme within a moving window \citep{liu_improved_2014}, allow the smoothing to use no later observation, thereby avoiding temporal leakage.
Throughout this work, the term ``causal'' is used in two senses.
The first is statistical and refers to the effect of an intervention, formalized through potential outcomes \citep{rubin_estimating_1974, holland_statistics_1986}.
The second is operational and requires that the estimate at time \(t\) use no later observation, as in the moving-window version of our wavelet smoothing.
The two senses are conceptually distinct, but become closely related when causal effects are estimated over time, as in this work.
In the moving-window version, smoothing adds nothing to the conditions under which the effect at time \(t\) is identified.
This is particularly relevant when treatments or confounders vary over time, since smoothing over the entire domain would mix into that value effects identified only under conditions on later times.

The contributions of this work are threefold.
First, we smooth the estimated \(\mathrm{FATE}\) with wavelets, treating it as a function that may be only piecewise regular, which allows jumps, peaks and other localized features to be better captured.
Second, we formulate an operationally causal version of the estimator, with simultaneous confidence bands that do not rely on Gaussianity and can be updated as new observations arrive.
In the electricity consumption example, this enables the grid operator to monitor the effect of dynamic pricing on household consumption after each new measurement.
Third, we introduce the Cumulative Functional Average Treatment Effect (\(\mathrm{CFATE}\)), which quantifies the effect accumulated since the start of treatment and allows the operator to assess whether it justifies maintaining the pricing policy.
The proposed procedures rely on the \texttt{R} \citep{r_core_team_2024} package \texttt{rLifting} \citep{dasilvaRLiftingHighPerformanceWavelet2026}, available on CRAN.

Section 2 presents the \(\mathrm{FATE}\), its identification conditions and the wavelet tools used in this work.
Section 3 describes the proposed estimators and their confidence bands, with proofs in the Supplementary Material.
Section 4 reports the simulation studies, Section 5 applies the methodology to the Low Carbon London experiment, and Section 6 concludes.

%%%%%%%%%%%%%%%%%%%%%%%%%%%%%%%%%%%%%%%%%%%%
\section{Background}
%%%%%%%%%%%%%%%%%%%%%%%%%%%%%%%%%%%%%%%%%%%%

Estimating a causal effect essentially involves comparing an outcome that actually occurred with the outcome that would have been observed under an alternative course of action. The theoretical framework and the assumptions under which causal effects can be identified from scalar outcomes can be found in \cite{rubin_estimating_1974} and \cite{holland_statistics_1986}.
The next subsections describe functional causal inference and wavelets, which form the basis of the proposed methodology.

\subsection{FATE and functional causal inference}
\label{sec-inferencia-causal-funcional}

Let \(Y_i^{(1)}(t)\) and \(Y_i^{(0)}(t)\) denote the potential outcome trajectories under treatment and control, respectively, for individual \(i=1,\ldots,N\) and time \(t\in\mathcal{T}\), where \(\mathcal{T}\) is the observation period, which contains the treatment assignment time \(t_{\mathrm{treat}}\).
The effect of the intervention refers to the post-intervention period, \(t\geq t_{\mathrm{treat}}\).
For each individual, \(A_i\in\mathcal{A}\equiv\{0,1\}\) denotes the treatment indicator, \(\mathbf{X}_i\) a vector of scalar pretreatment covariates, and \(Y_i(t)\) the observed outcome trajectory, so that only the outcome is functional.

The assumptions required for identifying the \(\mathrm{FATE}\) are analogous to those in the scalar setting \citep{rosenbaum_central_1983, hernan_causal_2023, ecker_causal_2024}.
First, mean exchangeability requires that, for every \(t\in\mathcal{T}\),
\[
    \mathbb{E}[Y^{(a)}(t)\mid A,\mathbf{X}]
    =
    \mathbb{E}[Y^{(a)}(t)\mid\mathbf{X}],
    \quad a\in\mathcal{A},
\]
which is weaker than full conditional independence and suffices because the \(\mathrm{FATE}\) is defined through means.
Second, positivity requires \(0<\mathbb{P}(A_i=a\mid\mathbf{X}_i)<1\) almost surely for every \(a\in\mathcal{A}\).
Third, consistency states that \(Y_i(t)=Y_i^{(a)}(t)\) whenever \(A_i=a\).
Finally, no interference requires that the potential outcomes of one individual do not depend on the treatment assigned to the others.

Under these assumptions, identification of the functional causal estimand, \(\mathrm{FATE}\equiv\theta(t)\), follows pointwise,
\begin{equation} \label{eq:fate_identificabilidade}
\begin{aligned}
    \theta(t)
    &= \mathbb{E}\big[Y^{(1)}(t)\big]-\mathbb{E}\big[Y^{(0)}(t)\big] \\
    &\overset{\text{(i)}}{=} \mathbb{E}\Big[\mathbb{E}\big[Y^{(1)}(t)\mid\mathbf{X}\big]-\mathbb{E}\big[Y^{(0)}(t)\mid\mathbf{X}\big]\Big] \\
    &\overset{\text{(ii)}}{=} \mathbb{E}\Big[\mathbb{E}\big[Y^{(1)}(t)\mid A=1,\mathbf{X}\big]-\mathbb{E}\big[Y^{(0)}(t)\mid A=0,\mathbf{X}\big]\Big] \\
    &\overset{\text{(iii)}}{=} \mathbb{E}\Big[\mathbb{E}\big[Y(t)\mid A=1,\mathbf{X}\big]-\mathbb{E}\big[Y(t)\mid A=0,\mathbf{X}\big]\Big].
\end{aligned}
\end{equation}

In Equation \eqref{eq:fate_identificabilidade}, the equalities follow from the law of iterated expectations and linearity of expectation (i), mean exchangeability (ii), and consistency (iii).
Positivity ensures that the conditional expectations associated with each treatment level are identifiable over the relevant covariate support.

Analogously, the effect can be defined for specific subpopulations.
The Functional Conditional Average Treatment Effect (FCATE) describes the effect for individuals with covariates \(\mathbf{x}\),
\[
    \theta(t,\mathbf{x})=\mathbb{E}\big[Y^{(1)}(t)-Y^{(0)}(t)\mid\mathbf{X}=\mathbf{x}\big].
\]
Under the same assumptions, it is identified by \(\mathbb{E}[Y(t)\mid A=1,\mathbf{X}=\mathbf{x}]-\mathbb{E}[Y(t)\mid A=0,\mathbf{X}=\mathbf{x}]\).
The Functional Average Treatment Effect on the Treated (FATT) and on the Controls (FATC) then follow by averaging the FCATE over the covariate distribution of each group,
\[
\begin{aligned}
    \theta_{\mathrm{FATT}}(t)&=\mathbb{E}\big[Y^{(1)}(t)-Y^{(0)}(t)\mid A=1\big]=\mathbb{E}\big[\theta(t,\mathbf{X})\mid A=1\big],\\
    \theta_{\mathrm{FATC}}(t)&=\mathbb{E}\big[Y^{(1)}(t)-Y^{(0)}(t)\mid A=0\big]=\mathbb{E}\big[\theta(t,\mathbf{X})\mid A=0\big].
\end{aligned}
\]

\cite{ecker_causal_2024} introduce a functional linear regression model  to estimate the conditional expectations appearing in Equation \eqref{eq:fate_identificabilidade}. Two separate regression models are fitted, one using only treated individuals (\(A=1\)) and the other using only individuals in the control group (\(A=0\)).
In their application, and also in that of \cite{testa_doubly-robust_2025}, the trajectories begin at or after treatment, so that both analyses refer only to \(t\geq t_{\mathrm{treat}}\).

Let \(N_a\) denote the number of individuals assigned to treatment level \(a\in\{0,1\}\), \(\boldsymbol{\zeta}^{(a)}(t)\) the vector of functional regression coefficients describing the effects of covariates \(\mathbf{X}\) within treatment group \(a\), and \(\epsilon_i^{(a)}(t)\) a stochastic error process. With \(\mathbf{X}_i\in\mathbb{R}^{P}\) including an intercept term, the model for each treatment group is given by
\begin{equation}
    Y_i(t)
    =
    \mathbf{X}_i^{\mathsf{T}}\boldsymbol{\zeta}^{(a)}(t)
    +
    \epsilon_i^{(a)}(t),
    \quad \text{for } A_i=a.
    \label{eq:ecker_modelo_regressao_funcional}
\end{equation}

In Equation \eqref{eq:ecker_modelo_regressao_funcional}, the superscript \((a)\) indicates that each potential outcome is associated with its own error process, whose distribution may differ across treatment groups. It does not imply that the intervention itself causes the error.

\cite{ecker_causal_2024} further assume that the error vector \(\boldsymbol{\epsilon}^{(a)}(t)\) follows a Multivariate Gaussian Process (MGP), denoted by \(\mathrm{MGP}(\mathbf{0},\sigma_a,\mathcal{I}_{N_a})\), where \(\mathcal{I}_{N_a}\) is the \(N_a\times N_a\) identity matrix. Under this specification, individuals are independent, whereas the temporal dependence within each of them is explicitly described by the covariance function
$
    \sigma_a(s,t)
    =
    \mathrm{Cov}\left(
    \epsilon_i^{(a)}(s),
    \epsilon_i^{(a)}(t)
    \right),
    \quad s,t\in\mathcal{T}.
$
Provided that the error process has mean zero conditionally on \(\mathbf{X}_i\) and \(A_i\), it follows that
$
    \mathbb{E}[Y_i(t)\mid A_i=a,\mathbf{X}_i]
    =
    \mathbf{X}_i^{\mathsf{T}}\boldsymbol{\zeta}^{(a)}(t),
$
thereby linking the regression model to the conditional expectations in Equation \eqref{eq:fate_identificabilidade}.

The treatment effect function \(\theta(t)\) is then estimated in two steps. First, the fitted models for the treated and control groups are used to generate two counterfactual predictions for each individual, based on \(\check{\boldsymbol{\zeta}}_{E}^{(1)}(t)\) and \(\check{\boldsymbol{\zeta}}_{E}^{(0)}(t)\), respectively. The estimated treatment effect is subsequently obtained by averaging the differences between these predictions over the entire sample:
\begin{equation}
\begin{aligned}
    \check{\theta}_{E}(t)
    &=
    \frac{1}{N}\sum_{i=1}^{N}
    \left(
    \mathbf{X}_i^{\mathsf{T}}\check{\boldsymbol{\zeta}}_{E}^{(1)}(t)
    -
    \mathbf{X}_i^{\mathsf{T}}\check{\boldsymbol{\zeta}}_{E}^{(0)}(t)
    \right) =
    \bar{\mathbf{X}}^{\mathsf{T}}
    \left(
    \check{\boldsymbol{\zeta}}_{E}^{(1)}(t)
    -
    \check{\boldsymbol{\zeta}}_{E}^{(0)}(t)
    \right).
\end{aligned}
\label{eq:ecker_estimador_fate}
\end{equation}

The same fitted models could also provide estimators of the remaining estimands.
The FCATE could be estimated by \(\mathbf{x}^{\mathsf{T}}\big(\check{\boldsymbol{\zeta}}_{E}^{(1)}(t)-\check{\boldsymbol{\zeta}}_{E}^{(0)}(t)\big)\), and replacing \(\mathbf{x}\) by the covariate mean of the treated or control individuals would yield the estimators of the \(\mathrm{FATT}\) and the \(\mathrm{FATC}\).

In their application, where the trajectories are observed at discrete time points, \cite{ecker_causal_2024} first apply monotone smoothing with cubic B-splines to each trajectory and then fit the regression models by pointwise ordinary least squares.

\cite{ecker_causal_2024} also propose simultaneous confidence bands with nominal coverage probability \(1-\alpha\) for \(\theta(t)\), expressed as
\begin{equation}
    \check{\theta}_{E}(t)
    \pm
    u_{\alpha}(t)\sqrt{C_{\theta}(t,t)},
    \label{eq:ecker_bandas_simultaneas}
\end{equation}
where \(C_{\theta}(s,t)\) is the covariance function of \(\check{\theta}_{E}\), determined by \(\sigma_0\), \(\sigma_1\) and the covariates of the two groups.
The bands are centered at the estimator and standardized by its standard deviation at each time point.
The threshold function \(u_{\alpha}(t)\), which may vary over time, is calibrated with results from random field theory \citep{lieblFastFairSimultaneous2023} so that the whole curve is covered with probability at least \(1-\alpha\).
Their validity relies on \(\check{\theta}_{E}\) being a Gaussian process, which holds under the assumed errors and a fixed regression design as long as every processing step is linear.
Such a guarantee does not automatically extend to nonlinear operations, such as wavelet coefficient thresholding or the adaptive selection of smoothing parameters.

\cite{testa_doubly-robust_2025} also address the estimation of the \(\mathrm{FATE}\) and propose a doubly robust estimator, which combines a propensity score model with an outcome regression and remains consistent when only one of them is correctly specified.
Both models may be fitted with flexible methods through cross-fitting, and the estimator converges to a Gaussian process in the space of continuous functions, from which simultaneous confidence bands can be constructed.
These guarantees require outcomes that are H\"older continuous in expectation, a condition that excludes jumps at fixed time points.
In their simulations and application, however, the bands are obtained from pointwise quantiles of this process, and coverage is measured as the fraction of the domain contained in them.
With these pointwise bands, the authors also report a simulation with jumps, outside the scope of the H\"older condition, in which coverage is maintained at the cost of wider bands.
Moreover, their theory treats the trajectories as observed without measurement error, and smoothing is left to a preprocessing step, which in their application consists of B-splines fitted to each complete curve.
Since the contribution of this work lies in the outcome model, we retain the regression of \cite{ecker_causal_2024} and set aside double robustness, which addresses a separate difficulty.
A doubly robust version of the proposed procedure is a possible extension, discussed in Section \ref{sec-consideracoes-finais}.

The assumptions above refer to a single intervention preceded by the covariates.
With time-varying confounders or repeated treatments, identification requires sequential versions of these assumptions, developed mainly for longitudinal data measured at discrete times \citep{hernan_causal_2023}.
Their extension to functional data is not immediate.
\cite{ying_causality_2024} establishes identification conditions for treatments and confounders observed in continuous time, with an outcome measured at the end of the study.

\subsection{Wavelets}

Wavelets offer several advantages over global function approximation methods, particularly in representing discontinuities, sharp peaks, and other localized features.
Although B-splines have local support, conventional spline-based smoothing typically relies on a globally specified resolution or regularization structure.
Consequently, when the underlying function exhibits spatially varying regularity, a single smoothing level may fail to capture localized irregularities without introducing excessive smoothing in other regions.
In this work, we adopt the following notion of regularity.

\begin{definition}[H\"older Regularity]\label{def:regularidade}
Let \(t^{*}\) be a point in the domain of \(f\) and let \(\nu\geq 0\).
We say that \(f\) is \emph{\(\nu\)-regular} at \(t^{*}\) if there exist a constant \(C>0\) and a polynomial \(P_{t^{*}}\) of degree at most \(\lfloor\nu\rfloor\) such that
\[
    |f(t)-P_{t^{*}}(t-t^{*})| \leq C\,|t-t^{*}|^{\nu}
\]
for every \(t\) in the domain of \(f\).
If the inequality holds with the same constant \(C\) for every \(t^{*}\), we say that \(f\) is \emph{uniformly \(\nu\)-regular} \citep[see][]{mallat_wavelet_2009}.
\end{definition}

The exponent \(\nu\) quantifies the local smoothness of \(f\) around \(t^{*}\) and may vary from point to point.
Since a jump discontinuity is compatible only with \(\nu=0\), we use ``uniformly regular'' to mean uniformly \(\nu\)-regular for some \(\nu>0\).
The proposed methodology does not require the treatment effect to be uniformly regular.
The effects we have in mind are bounded and piecewise regular, that is, uniformly regular between a finite number of points at which \(\nu=0\), such as jumps.
Wavelet representations accommodate these points through coefficients localized around them, whereas conventional spline smoothing yields a smooth curve by construction and tends to spread a discontinuity over neighboring time points.

\subsubsection{Discrete wavelet transform and lifting scheme}\label{sec-lifting}
A wavelet is a localized oscillating function \(\psi(t)\) whose dilations and translations, \(\psi_{j,n}(t)=2^{j/2}\psi(2^{j}t-n)\), with \(j,n\in\mathbb{Z}\), represent a function at different resolution levels and time locations \citep[see][]{mallat_wavelet_2009, vidakovic_statistical_1999}.
In the Multiresolution Analysis (MRA), the approximation of a function at a given level is split into a coarser approximation and the details lost between the two levels \citep{mallat_theory_1989}, which provides the basis for the Discrete Wavelet Transform (DWT).

Introduced by \cite{sweldens_lifting_1995} and subsequently developed by \cite{daubechies_factoring_1998}, the lifting scheme provides a more flexible framework for implementing the DWT through four operations: splitting, prediction, update, and scaling.
Taking the observed sequence as the finest approximation, \(s_J[\kappa]=f[\kappa]\), with \(T\) observations, taken here to be even, the splitting step separates the even-indexed coefficients, \(s_{J,\text{even}}[\kappa]=s_J[2\kappa]\), from the odd-indexed ones, \(s_{J,\text{odd}}[\kappa]=s_J[2\kappa+1]\).
Since neighboring observations of sufficiently regular signals tend to be close in value, a prediction operator \(\mathcal{P}\), whose specification depends on the wavelet family, estimates the latter from the former.
The prediction residuals define the detail coefficients,
\begin{equation}
\begin{aligned}
    \hat{s}_{J,\text{odd}}[\kappa]
    &=\mathcal{P}\!\big(s_{J,\text{even}}\big)[\kappa],\\
    d_{J-1}[\kappa]
    &=s_{J,\text{odd}}[\kappa]
    -\hat{s}_{J,\text{odd}}[\kappa].
\end{aligned}
\label{eq:lifting-predictor-detail}
\end{equation}

Retaining only the even-indexed observations may introduce aliasing and fail to preserve properties of the original signal, such as its average or certain polynomial moments.
To address this issue, an update operator \(\mathcal{U}\) modifies the approximation coefficients using the detail coefficients of Equation \eqref{eq:lifting-predictor-detail},
\begin{equation}
    s_{J-1}[\kappa]
    =
    s_{J,\text{even}}[\kappa]
    +
    \mathcal{U}\!\big(d_{J-1}\big)[\kappa].
\end{equation}
Finally, the scaling step multiplies both sets of coefficients by normalization constants, thereby making their magnitudes comparable across resolution levels, and the same operations are applied to the approximation coefficients until the desired number of levels is reached.
The result consists of the detail coefficients of every level and the approximation coefficients of the coarsest one.
Since the scaling can be undone by division and the other operations by reversing their order and signs, the inverse transform is obtained directly and reconstructs the sequence from these coefficients exactly.

Near the two ends of a finite sequence, the prediction and update operators may require values that fall outside it, depending on the wavelet family and on the sequence length.
Common solutions extend the sequence by periodic repetition, symmetric reflection, zero padding or local polynomial extrapolation, or modify the filters near the boundaries \citep[see][]{mallat_wavelet_2009}.

\subsubsection{Wavelet shrinkage}\label{sec-limiarizacao}
We assume that the observed discrete signal consists of the function of interest contaminated by additive noise,
\begin{equation}
    f[k] = f(t_k) + e_k,
    \quad k=0,\dots,T-1,\; T\in\mathbb{N},
    \label{eq:thresholding-model}
\end{equation}
\noindent where the terms \(e_k\sim\mathrm{N}(0,\sigma^2)\) are independent, \(\sigma>0\), and \(t_k\) denotes the location of the \(k\)-th observation.
In the proposed methodology, this signal is the pointwise estimate of the treatment effect, whose noise reflects sampling variability and may be dependent over time.
Independence is therefore a working assumption, and the simulation studies also include temporally correlated errors.

The detail coefficients are then noisy versions of those of \(f\), denoted by \(d^{f}_j[\kappa]\),
\begin{equation}
    d_j[\kappa]
    =
    d^{f}_j[\kappa]+\rho_j[\kappa],
    \label{eq:thresholding-details}
\end{equation}
\noindent where \(\rho_j[\kappa]\sim\mathrm{N}(0,\sigma^2)\) under an orthonormal DWT, a property that does not generally extend to biorthogonal wavelets.
Since many functions of practical interest have approximately sparse representations, whereas white noise spreads its energy across all coefficients, coefficients of small magnitude are potentially dominated by noise and may be attenuated or removed.
Only the detail coefficients are thresholded, while the approximation coefficients of the coarsest level are kept unchanged.

Hard and soft thresholding are the classical shrinkage rules \citep{donoho_ideal_1994}, whereas semisoft thresholding \citep{gao_waveshrink_1997} and the smoothly clipped absolute deviation (SCAD) rule \citep{antoniadis_regularization_2001} seek to balance their limitations.
See \cite{vidakovic_statistical_1999} for an overview of shrinkage rules and policies to select the threshold value.
The threshold \(\lambda\) may be common to all coefficients or vary with the resolution level, yielding values \(\lambda_j\).
It depends on the noise level, estimated by \(\hat{\sigma}\), the median absolute deviation of the finest-level detail coefficients divided by 0.6745 \citep{donoho_ideal_1994}.
The universal rule takes \(\lambda=\hat{\sigma}\sqrt{2\log n}\), where \(n\) is the number of coefficients considered, possibly rescaled by a tuning constant \citep{donoho_ideal_1994}.
For level-dependent values, this rule may be applied to the finest level only, with the threshold of each coarser level obtained recursively from that of the next finer one, being equal to or smaller than it \citep{liu_improved_2014}.
Alternatively, Stein's unbiased risk estimate (SURE) may be minimized separately at each level, so that each \(\lambda_j\) is determined by its own coefficients \citep{donoho_adapting_1995}.

The smoothing operator \(\mathcal{M}\) of Section \ref{sec-estimador-offline} therefore consists of the forward transform, the thresholding of the detail coefficients and the inverse transform.
Any wavelet family, threshold rule and shrinkage function may be combined, and the choices adopted in this study are reported together with its results.

\section{Proposed methodology}
The contributions of this work are threefold.
First, we smooth the estimated \(\mathrm{FATE}\) with wavelets, which allows jumps, peaks and other localized features of the treatment effect to be better captured.
Second, we formulate a version of the estimator that respects operational causality (see Definition \ref{def:vazamento}) and can be updated as new observations arrive, with simultaneous confidence bands.
Third, we introduce the Cumulative Functional Average Treatment Effect (\(\mathrm{CFATE}\)), which quantifies the effect accumulated since the start of treatment and is defined as follows:

\begin{definition}[\(\mathrm{CFATE}\)]\label{def:cfate}
Let \(\theta(t)\) denote the \(\mathrm{FATE}\).
The \(\mathrm{CFATE}\) is
\[
    \Theta(t)
    =
    \int_{t_{\mathrm{treat}}}^{t}
    \theta(s)\,ds,
    \qquad t\geq t_{\mathrm{treat}}.
\]
\end{definition}

In the electricity consumption example, a dynamic tariff may reduce consumption at some hours and increase it at others, and \(\Theta(t)\) informs the grid operator of the balance between these changes up to time \(t\).

The proposed methodology for estimating the \(\mathrm{FATE}\) and the \(\mathrm{CFATE}\) consists of three stages.
In the first stage, the \(\mathrm{FATE}\) is estimated at each time point by regression on the observed outcomes, and the resulting curve is integrated to obtain the \(\mathrm{CFATE}\).
In the second stage, both curves are smoothed via wavelet thresholding, a step that is optional for the \(\mathrm{CFATE}\).
In the third stage, simultaneous confidence bands are constructed for both curves through a nonparametric bootstrap.

\subsection{Pointwise estimation}\label{sec-estimador-pontual}\label{sec-cfate}

We retain the identification assumptions and the linear outcome regression of Section \ref{sec-inferencia-causal-funcional}.
Whereas \cite{ecker_causal_2024} and \cite{testa_doubly-robust_2025} model the outcomes as continuous trajectories observed without measurement error, we allow them to be recorded with additional white noise on a grid \(t_0<t_1<\cdots<t_{T-1}\) shared by all \(N\) sampling units,
\[
    Y_i(t_k)
    =
    \mathbf{X}_i^{\mathsf{T}}\boldsymbol{\zeta}^{(a)}(t_k)
    +
    \epsilon_i^{(a)}(t_k)
    +
    \eta_{ik},
    \quad \text{for } A_i=a,
\]
where the errors \(\eta_{ik}\) have mean zero and are independent of each other, of \(\mathbf{X}_i\), of \(A_i\) and of \(\epsilon_i^{(a)}\).
Since \(\eta_{ik}\) has mean zero, it does not affect identification of the \(\mathrm{FATE}\) and contributes only additional noise to its estimator.
While the trajectories in their applications begin at or after treatment, we also allow the grid to start before \(t_{\mathrm{treat}}\).

The estimator of \cite{ecker_causal_2024} in Equation \eqref{eq:ecker_estimador_fate} is obtained by pointwise ordinary least squares, applied in their empirical study to previously smoothed trajectories.
We retain its form, but fit the coefficients directly to the noisy outcomes, which yields different estimates \(\hat{\boldsymbol{\zeta}}^{(a)}(t_k)\) and, consequently, a different estimator of the \(\mathrm{FATE}\),
\begin{equation}
\begin{aligned}
    \hat{\theta}(t_k)
    &=
    \bar{\mathbf{X}}^{\mathsf{T}}
    \left(
    \hat{\boldsymbol{\zeta}}^{(1)}(t_k)
    -
    \hat{\boldsymbol{\zeta}}^{(0)}(t_k)
    \right) \\
    &=
    \bar{\mathbf{X}}^{\mathsf{T}}
    \left[
    \big(\mathbf{X}_{(1)}^{\mathsf{T}}\mathbf{X}_{(1)}\big)^{-1}
    \mathbf{X}_{(1)}^{\mathsf{T}}\mathbf{Y}_{(1)}(t_k)
    -
    \big(\mathbf{X}_{(0)}^{\mathsf{T}}\mathbf{X}_{(0)}\big)^{-1}
    \mathbf{X}_{(0)}^{\mathsf{T}}\mathbf{Y}_{(0)}(t_k)
    \right] \\
    &=
    \sum_{i=1}^{N} w_i\,Y_i(t_k),
\end{aligned}
\label{eq:fate_pontual}
\end{equation}
where \(\mathbf{X}_{(a)}\) and \(\mathbf{Y}_{(a)}(t_k)\) are the covariate matrix and the vector of observed outcomes of the units with \(A_i=a\), and \(w_i=(2a-1)\,\bar{\mathbf{X}}^{\mathsf{T}}\big(\mathbf{X}_{(a)}^{\mathsf{T}}\mathbf{X}_{(a)}\big)^{-1}\mathbf{X}_i\) for \(A_i=a\).
Replacing \(\bar{\mathbf{X}}\) by the covariate mean of the treated or of the control units yields estimators of the \(\mathrm{FATT}\) and the \(\mathrm{FATC}\) from the same fitted coefficients, and the procedures of the following subsections apply to them in the same way.
The \(\mathrm{CFATE}\) is then estimated by applying the trapezoidal rule to these values,
\begin{equation}
    \hat{\Theta}(t_k)
    =
    \sum_{t_{\mathrm{treat}}\leq t_j<t_k}
    \frac{\hat{\theta}(t_j)+\hat{\theta}(t_{j+1})}{2}\,
    (t_{j+1}-t_j).
    \label{eq:cfate_trapezio}
\end{equation}

Since the weights depend only on covariates and treatment indicators, a new time point requires only the outcomes observed at that instant and adds a single trapezoid to \(\hat{\Theta}\).
Both estimates are therefore available in real time by construction, although they still carry part of the noise of the individual trajectories.

\subsection{Asymptotic properties of the estimator}\label{sec-supp-bands}

This section states and proves the properties of the pointwise estimator as the number of sampling units \(N\) grows, with the time point \(t_k\) and the number of time points \(T\) held fixed (\(T\) need not be known in advance).

The sampling units \(\big(\mathbf{X}_i,A_i,Y_i(t_0),\ldots,Y_i(t_{T-1})\big)\), \(i=1,\ldots,N\), are independent and identically distributed, and the outcomes follow the model of Section \ref{sec-estimador-pontual},
\[
    Y_i(t_j)
    =
    \mathbf{X}_i^{\mathsf{T}}\boldsymbol{\zeta}^{(a)}(t_j)
    +
    \epsilon_i^{(a)}(t_j)
    +
    \eta_{ij},
    \quad \text{for } A_i=a.
\]
We assume that \(\mathbf{X}_i\), \(\epsilon_i^{(a)}(t_j)\) and \(\eta_{ij}\) have finite fourth moments, that \(\mathbb{E}\{\epsilon_i^{(a)}(t_j)+\eta_{ij}\mid\mathbf{X}_i,A_i=a\}=0\), that \(\mathbb{P}(A_i=a)>0\) and that the matrix \(\mathbf{Q}_a=\mathbb{E}(\mathbf{1}\{A_i=a\}\mathbf{X}_i\mathbf{X}_i^{\mathsf{T}})\) is invertible, for \(a\in\{0,1\}\).
The target is
\[
    \theta(t_j)
    =
    \mathbb{E}(\mathbf{X}_i)^{\mathsf{T}}
    \left(
    \boldsymbol{\zeta}^{(1)}(t_j)-\boldsymbol{\zeta}^{(0)}(t_j)
    \right),
\]
which is the \(\mathrm{FATE}\) under the identification assumptions of Section \ref{sec-inferencia-causal-funcional}.

\begin{proposition}\label{prop:pontual}
Under the conditions above, \(\hat{\theta}(t_j)\) converges in probability to \(\theta(t_j)\) for every \(j\), and the vector with entries \(\sqrt{N}\{\hat{\theta}(t_j)-\theta(t_j)\}\), \(j=0,\ldots,T-1\), converges in distribution to \(\mathcal{N}(\mathbf{0},\Sigma)\), for a covariance matrix \(\Sigma\).
\end{proposition}

\begin{proof}
The estimator \(\hat{\theta}(t_j)\) is a function of the sample means of \(\mathbf{X}_i\) and, for \(a\in\{0,1\}\), of \(\mathbf{1}\{A_i=a\}\mathbf{X}_i\mathbf{X}_i^{\mathsf{T}}\) and \(\mathbf{1}\{A_i=a\}\mathbf{X}_iY_i(t_j)\), which have finite variances.
Since \(\mathbf{Q}_a\) is invertible, this function is continuously differentiable in a neighborhood of the expectations of these means and equals \(\theta(t_j)\) at them.
The result follows from the multivariate central limit theorem and the delta method (Theorem 3.1 of \cite{van_der_vaart_asymptotic_1998}).
\end{proof}

The covariance \(\Sigma\) reflects both the errors of the two regressions, including their temporal correlation, and the estimation of \(\mathbb{E}(\mathbf{X}_i)\) by \(\bar{\mathbf{X}}\).

Since \(|\tilde{\theta}(t_j)-\theta(t_j)|\leq|\tilde{\theta}(t_j)-\hat{\theta}(t_j)|+|\hat{\theta}(t_j)-\theta(t_j)|\), the smoothed estimator is also consistent whenever the change introduced by smoothing vanishes in probability, as when the thresholds tend to zero.

\subsection{Wavelet smoothing}\label{sec-estimador-offline}\label{sec-estimador-online}

In the applications of \cite{ecker_causal_2024} and \cite{testa_doubly-robust_2025}, each trajectory is smoothed over its entire domain, which violates operational causality (see Definition \ref{def:vazamento}) and makes it infeasible to estimate the effect while the data are being collected.
To address both issues, we consider a smoothing operator with a causal version and apply it to \(\hat{\theta}\) rather than to each trajectory, for two reasons.
First, averaging across sampling units attenuates the noise that is independent among them, so that the thresholds act on a curve with a higher signal-to-noise ratio.
This strategy has theoretical support in the related problem of estimating a common mean function from several curves with Gaussian noise, for which \cite{giacofci_minimax_2018} show that averaging followed by thresholds adapted to each level and location is near-minimax over Besov classes.
Second, it is faster, as the point estimate requires smoothing one curve instead of \(N\), and the confidence bands of Section \ref{sec-bootstrap-ic} require no further smoothing.

The smoothed estimator is \(\tilde{\theta}=\mathcal{M}(\hat{\theta})\), where \(\mathcal{M}\) is a wavelet thresholding operator as described in Section \ref{sec-limiarizacao}.
Whether \(\tilde{\theta}\) can be reported while the data are being collected depends on \(\mathcal{M}\), according to the following definition:

\begin{definition}[Operational Causality and Temporal Leakage]\label{def:vazamento}
Let \(f[k]\), \(k\in\{0,1,\dots,T-1\}\), be a discrete signal.
A smoothing operator \(\mathcal{M}\) is \emph{operationally causal} (or \emph{non-anticipative}, see \cite{oppenheim_discrete-time_2010}) if \(\mathcal{M}(f)[k]\) depends only on \(\{f[s]:s\leq k\}\) for every \(k\).
Otherwise, it presents \emph{temporal leakage}.
\end{definition}

We consider two versions of \(\mathcal{M}\), namely non-causal and causal.
The non-causal version smooths the complete curve, possibly averaging the reconstructions over several shifts as in the cycle spinning of \cite{coifman_translation_1995}, and therefore exhibits temporal leakage.
It is suited to retrospective analyses of settings such as those of \cite{ecker_causal_2024} and \cite{testa_doubly-robust_2025}, in which there are neither later treatments nor time-varying confounders.
In these settings, it also provides a performance ceiling for the causal version.

The causal version is operationally causal, since its output at \(t_k\) depends only on the pointwise estimates up to \(t_k\).
It can therefore be employed while the data are being collected, and also in designs with time-varying confounders, repeated treatments or treatment decisions based on the outcomes observed so far.
In these designs, identification remains the task of the pointwise estimator, and extending the proposed methodology to them would require replacing the first stage with an estimator suited to the design.

At each \(t_k\), we smooth the window formed by the \(W\) most recent estimates and retain only the value at \(t_k\), recomputing the transform through the lifting scheme, which can reduce its computational cost (see \cite{liu_improved_2014}).
Until the first window of \(W\) estimates is available, we report the raw estimate without smoothing.
The noise scale and the thresholds are computed again within each window, so that they involve no later observation.
When the transform requires values beyond the ends of the window, we obtain them with one of the extensions of Section \ref{sec-lifting}, such as the symmetric reflection adopted in the simulation studies.
To reduce the dependence on a particular alignment, the outputs of a few windows of slightly different lengths may be averaged, with a purpose similar to that of the window cycle spinning of \cite{xia_online_2007}.

Smoothing the \(\mathrm{CFATE}\) is optional, since integration already attenuates much of the rapidly varying noise in \(\hat{\theta}\).
When a regular curve is needed, for instance to compare shapes across groups or to locate the time at which the accumulated effect stabilizes, we define \(\tilde{\Theta}=\mathcal{M}_{\Theta}(\hat{\Theta})\), where \(\mathcal{M}_{\Theta}\) is one of the two versions above with its wavelet family and thresholding configuration selected separately for \(\hat{\Theta}\).
When the grid starts before \(t_{\mathrm{treat}}\), \(\hat{\Theta}\) is also computed at the earlier points, as minus the trapezoidal sum from \(t_k\) to the first grid point at or after \(t_{\mathrm{treat}}\), which provides history for the moving windows.

\subsection{Simultaneous confidence bands}\label{sec-bootstrap-ic}

The bands in Equation \eqref{eq:ecker_bandas_simultaneas} rely on Gaussianity, which the proposed model does not require.
We therefore adopt a nonparametric bootstrap.
For \(b=1,\ldots,B\), we resample the sampling units with replacement, keeping each trajectory whole, and recompute the pointwise estimate \(\hat{\theta}^{*}_b\).
The resamples are not smoothed, and both bands proposed next contain the reported curve \(\tilde{\theta}\).

The bands are calibrated on the largest deviation up to the current time point.
For \(t_k\geq t_{\mathrm{treat}}\), let
\begin{equation}
\begin{aligned}
    D_b(t_k)
    &=
    \max_{t_{\mathrm{treat}}\leq t_j\leq t_k}
    \big|\hat{\theta}^{*}_b(t_j)-\tilde{\theta}(t_j)\big|, \\
    D_{0,b}(t_k)
    &=
    \max_{t_{\mathrm{treat}}\leq t_j\leq t_k}
    \big|\hat{\theta}^{*}_b(t_j)-\hat{\theta}(t_j)\big|,
\end{aligned}
\label{eq:desvio_maximo_parcial}
\end{equation}
and let \(q_k\) and \(q_{0,k}\) be the empirical \((1-\alpha)\) quantiles of \(D_b(t_k)\) and \(D_{0,b}(t_k)\), respectively, over the \(B\) resamples.
The deviations in \(D_b\) are measured from the reported curve, whereas those in \(D_{0,b}\) are measured from the pointwise estimate and yield the band \(\hat{\theta}\pm q_{0,k}\) that would be reported without smoothing.

The centered band is \(\tilde{\theta}(t_j)\pm q_k\), for \(t_{\mathrm{treat}}\leq t_j\leq t_k\).
Since its half-width is constant over time, it follows the shape of the reported curve, and we recommend it when that shape is of interest, peaks and discontinuities included.
The widened band has limits
\begin{equation}
    \Big[
    \min\big\{\hat{\theta}(t_j)-q_{0,k},\,\tilde{\theta}(t_j)\big\},\;
    \max\big\{\hat{\theta}(t_j)+q_{0,k},\,\tilde{\theta}(t_j)\big\}
    \Big],
    \label{eq:banda_alargada}
\end{equation}
that is, it is the band of the unsmoothed estimate, extended wherever the reported curve leaves it.
It is not centered at \(\tilde{\theta}\) and may be irregular, but it remains close in width to the unsmoothed band whenever the curve seldom leaves it, and the effect is still reported as the curve \(\tilde{\theta}\) instead of the noisier \(\hat{\theta}\).
We recommend it when the irregularity of the limits is not a concern.

We state their coverage as the number of sampling units grows, with the number of time points held fixed, although this number need not be known in advance.
For a given \(k\), covering \(\theta\) means containing \(\theta(t_j)\) for all \(t_{\mathrm{treat}}\leq t_j\leq t_k\).
The widened band covers \(\theta\) with asymptotic probability at least \(1-\alpha\) whatever the smoothed curve, since it contains \(\hat{\theta}\pm q_{0,k}\), whose coverage tends to \(1-\alpha\).
The centered band, in contrast, requires a condition on the smoothed curve.
It covers \(\theta\) exactly when the largest error of \(\tilde{\theta}\) is at most \(q_k\).
By the inequality of \cite{anderson_integral_1955}, \(q_k\geq q_{0,k}\) is expected in large samples, which makes it enough that
\begin{equation}
    \mathbb{P}\Big(
    \max_{t_{\mathrm{treat}}\leq t_j\leq t_k}
    \big|\tilde{\theta}(t_j)-\theta(t_j)\big|\leq q_{0,k}
    \Big)
    \geq 1-\alpha,
    \label{eq:condicao_banda_centrada}
\end{equation}
that is, that the largest error of the smoothed curve remain within the half-width of the unsmoothed band with the required probability.
Both quantiles are computed from the same resamples, so the inequality \(q_k\geq q_{0,k}\) can be checked in the data.
The condition above, however, cannot be verified, as the largest error is unknown in practice, and it need not hold for every effect and operator.
The advantage of the centered band over the widened one lies in its shape, which follows the reported curve.
A third construction, \(\tilde{\theta}(t_j)\pm\big(q_{0,k}+\max_{t_{\mathrm{treat}}\leq t_s\leq t_k}|\tilde{\theta}(t_s)-\hat{\theta}(t_s)|\big)\), follows the shape of the curve and requires no condition, but is at least as wide as both.
None of these guarantees is specific to wavelets, since they hold for any smoother applied to \(\hat{\theta}\), including splines.

A natural alternative, which we call the smoothed-resample band, smooths each resample with \(\mathcal{M}\) and calibrates the band on the deviations of \(\mathcal{M}(\hat{\theta}^{*}_b)\) from \(\tilde{\theta}\).
We do not adopt it.
The resamples do not reproduce the bias introduced by smoothing, so this band need not cover \(\theta\) at the nominal level, even when the condition in Equation \eqref{eq:condicao_banda_centrada} holds.

In retrospective studies, the bands are computed once, with \(k=T-1\).
In real time, the units that form each resample are drawn only once, and, as each \(t_k\) arrives, \(\hat{\theta}^{*}_b(t_k)\) is computed and the deviations are updated through \(D_b(t_k)=\max\{D_b(t_{k-1}),\,|\hat{\theta}^{*}_b(t_k)-\tilde{\theta}(t_k)|\}\), and analogously for \(D_{0,b}\).
The bands at \(t_k\) thus use only outcomes observed up to \(t_k\) and are also operationally causal.
As \(q_k\) and \(q_{0,k}\) cannot decrease, later updates may widen the bands over past time points.
This revises only the stated uncertainty, not the estimate, so identification is not affected.

The same constructions apply to the \(\mathrm{CFATE}\), with \(\hat{\Theta}\), \(\hat{\Theta}^{*}_b\) (obtained by integrating each \(\hat{\theta}^{*}_b\)) and \(\tilde{\Theta}\) in place of \(\hat{\theta}\), \(\hat{\theta}^{*}_b\) and \(\tilde{\theta}\).
When the \(\mathrm{CFATE}\) is not smoothed, the centered and widened bands coincide.

We study the asymptotic properties of the confidence bands in Section S1 of the Supplementary Material, which also presents an example in which the smoothed-resample band falls short of the nominal coverage.

%%%%%%%%%%%%%%%%%%%%%%%%%%%%%%%%%%%%%%%%%%%%
\section{Simulation studies}\label{sec-simulacao}
%%%%%%%%%%%%%%%%%%%%%%%%%%%%%%%%%%%%%%%%%%%%

This section evaluates the proposed methodology in a factorial simulation study built around three questions.
The first is how much wavelet smoothing reduces the error of the pointwise estimate, and how it affects the coverage of the simultaneous bands, relative to the unsmoothed estimate and to spline-based approaches.
The second is how much accuracy is lost when the smoothing is required to be operationally causal.
The third is whether the causal estimator can run in real time with parameters chosen from the observed data alone.

The proposed methodology is implemented with \texttt{rLifting}, an \texttt{R} package available on CRAN and GitHub (see \cite{dasilvaRLiftingHighPerformanceWavelet2026}),\footnote{\url{https://github.com/mkyou/rLifting}} which supports causal smoothing in moving windows, unlike established packages such as \texttt{wavelets}, \texttt{waveslim} and \texttt{wavethresh} (see \cite{aldrich_wavelets_2005, brandon_whitcher_waveslim_2001, nason_wavethresh_1999}), designed primarily for signals that are available in full.

\subsection{Design}\label{sec-simulacao-desenho}

The design is adapted from the simulation of \cite{ecker_causal_2024}.
We generate \(N\) individuals with nine mutually independent pretreatment covariates, where \(X_{i1}\sim\mathrm{N}(-2.3,\,1.2^2)\), \(X_{i2}\sim\mathrm{N}(8.3,\,4.1^2)\), \(X_{i6}\sim\mathrm{N}(11.8,\,0.9^2)\), \(X_{i5}\sim\mathrm{Pois}(2.3)\), and \(X_{i3}\), \(X_{i4}\), \(X_{i7}\), \(X_{i8}\) and \(X_{i9}\) are Bernoulli variables with probabilities \(0.019\), \(0.710\), \(0.023\), \(0.297\) and \(0.112\), respectively.
The outcomes are observed on a regular grid of \(T\) points over \([20,80]\), and the treatment is assigned at \(t_{\mathrm{treat}}=50\).
Treatment assignment depends on the covariates, thereby inducing confounding, according to the logistic model
\begin{equation}\label{eq:propensao}
\begin{aligned}
    \mathrm{logit}\,\mathbb{P}(A_i=1\mid\mathbf{X}_i)
    ={}&-6.194-0.052X_{i1}-0.001X_{i2}+0.020X_{i3}-0.097X_{i4}-0.056X_{i5}\\
    &+0.510X_{i6}+0.568X_{i7}+0.674X_{i8}+0.851X_{i9}.
\end{aligned}
\end{equation}

The outcomes follow the linear model of Section \ref{sec-estimador-pontual}, with \(\mathbf{X}_i\) formed by the intercept and the nine covariates, so that \(P=10\),
\begin{equation}\label{eq:simulacao-modelo}
    Y_i(t_k)
    =
    \mathbf{X}_i^{\mathsf{T}}\boldsymbol{\zeta}^{(A_i)}(t_k)
    +
    \epsilon_i(t_k)
    +
    \eta_{ik},
    \qquad
    \boldsymbol{\zeta}^{(1)}(t)
    =
    \boldsymbol{\zeta}^{(0)}(t)
    +
    \frac{\delta(t)}{K_1}\,\mathbf{1}_P,
\end{equation}
where \(\mathbf{1}_P\) is the vector of ones, \(K_1=10\) and \(\delta(t)=0\) for \(t<t_{\mathrm{treat}}\).
The coefficients \(\boldsymbol{\zeta}^{(0)}(t)\) of the control group are smooth functions of time that we specified and are given in Section S2.1 of the Supplementary Material.
The treatment effect therefore varies with the covariates, and the true \(\mathrm{FATE}\) is
\[
    \theta(t)=\frac{\delta(t)}{K_1}\,\Bigl(1+\sum_{k=1}^{9}\bar{X}_k\Bigr),
\]
where \(\bar{X}_k\) is the mean of the \(k\)-th covariate over the \(N\) individuals.
The error \(\epsilon_i(t)\) is a Gaussian Ornstein--Uhlenbeck process with standard deviation \(\kappa_{\mathrm{c}}u\) and \(\mathrm{Corr}\bigl(\epsilon_i(t),\epsilon_i(t')\bigr)=\mathrm{e}^{-|t-t'|/5}\), and \(\eta_{ik}\) is Gaussian white noise with standard deviation \(\kappa_{\mathrm{w}}u\), independent of \(\epsilon_i\).
The scale \(u\) is half the standard deviation of \(\theta(t)\) over \(t\geq t_{\mathrm{treat}}\), so that the signal-to-noise ratio is comparable across effects.
We consider \((\kappa_{\mathrm{w}},\kappa_{\mathrm{c}})\in\{(2,2),(2,0),(0,2)\}\), which contain both components of the error and each of them in isolation.
In a pilot, replacing the correlated component by a scaled Student's \(t\) distribution with five degrees of freedom led to practically the same results for the unsmoothed estimator, so only Gaussian errors are reported.

\begin{figure}[htbp]
    \centering
    \includegraphics[width=0.85\linewidth]{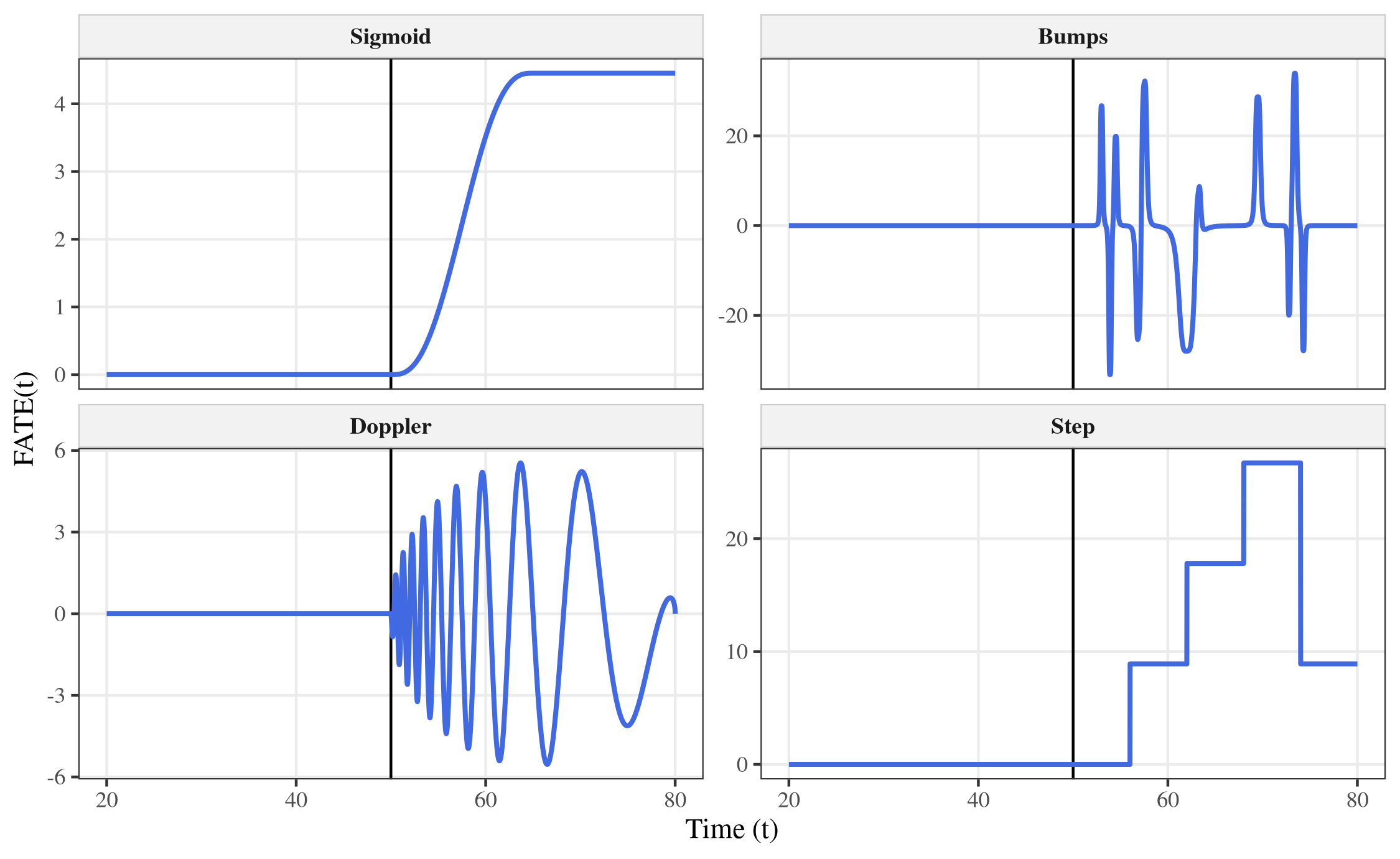}
    \caption{True \(\mathrm{FATE}\) of the four treatment effect scenarios, \(\theta(t)=\delta(t)K_1^{-1}\bigl(1+\sum_{k}\bar{X}_k\bigr)\), computed with the expected value of each covariate. The vertical line indicates the treatment assignment time \(t_{\mathrm{treat}}=50\).}
    \label{fig:efeitos}
\end{figure}

We consider four treatment effect scenarios for \(\delta(t)\), named \emph{Sigmoid}, \emph{Bumps}, \emph{Doppler} and \emph{Step}.
They are displayed in Figure \ref{fig:efeitos}.
The \emph{Sigmoid} effect is smooth, whereas the others have localized features that are harder to capture: \emph{Step} has four jumps, at which \(\nu=0\) in Definition \ref{def:regularidade}, \emph{Doppler} has regularity that varies along the domain, with oscillations of increasing frequency toward \(t_{\mathrm{treat}}\), and \emph{Bumps} has narrow peaks.

We consider \(N\in\{1000,4000\}\) and \(T\in\{256,1024,4096\}\), which, combined with the four effects and the three noise settings, yield 72 configurations, each replicated \(R=1000\) times.
Performance is assessed for \(t\geq t_{\mathrm{treat}}\) through three measures computed in each replication and averaged over them.
The first is the normalized root mean squared error (NRMSE), the root mean squared error of the estimated curve divided by the range of \(\theta(t)\) over \(t\geq t_{\mathrm{treat}}\).
The second is the bias, the mean of the estimation error, and the third is the simultaneous coverage, the proportion of replications in which the \(95\%\) band contains \(\theta(t_k)\) at every \(t_k\geq t_{\mathrm{treat}}\).
The same measures are computed for the \(\mathrm{CFATE}\).
We estimate it by integrating \(\hat{\theta}\) with the trapezoidal rule of Equation \eqref{eq:cfate_trapezio} and smoothing the result, except for smooth-then-estimate, which integrates its own estimate.
The estimate is compared with the integral of \(\theta(t)\) obtained in the same way.

\subsection{Compared methods}\label{sec-simulacao-metodos}

All methods estimate the effect through the pointwise estimator of Section \ref{sec-estimador-pontual} and differ in whether, and at which stage, smoothing is applied.
The unsmoothed \(\hat{\theta}\) is the main reference for every comparison.
Smoothing can be applied to each trajectory before the estimation or to the estimated curve after it.
For linear smoothers, such as splines with fixed parameters, the two orders coincide.
For smoothers that apply nonlinear transformations, such as wavelet thresholding, or whose parameters are chosen from the data, such as splines with the generalized cross-validation (GCV) of \cite{craven_smoothing_1978}, this is not true.
Smooth-then-estimate smooths each trajectory with a spline whose penalty parameter is chosen by GCV before the estimation, as in \cite{testa_doubly-robust_2025}.
Note that this method retains only their smoothing step, not their doubly robust estimator, because the purpose is to isolate the effect of smoothing before the estimation.
It shows how the estimation behaves when the outcomes are smoothed as in their application, and it allows us to evaluate the oversmoothing discussed in the Introduction, since a parameter suited to an individual trajectory does not suit the average effect.

The remaining methods smooth \(\hat{\theta}\) and are separated according to Definition \ref{def:vazamento}.
The causal ones estimate the effect at \(t_k\) using only the estimates up to \(t_k\).
Our proposal, the causal wavelet, is the causal version of \(\mathcal{M}\) computed in moving windows of \(W\) estimates, optionally averaging the outputs of four windows of slightly different lengths.
Although it is based on wavelets, the framework admits other causal smoothers, and we include two of them as baselines.
The first is the causal spline, which fits a penalized cubic spline to the estimates up to \(t_k\) and reports its last fitted value.
The second is the exponentially weighted moving average (EWMA), \(\tilde{\theta}(t_k)=w\,\hat{\theta}(t_k)+(1-w)\,\tilde{\theta}(t_{k-1})\).

The non-causal methods use the complete curve and therefore indicate the accuracy attainable when later observations are available.
In the present design, with a single intervention and time-fixed pretreatment covariates, they serve to measure the cost of not being able to look at the future, and we expected them to be more accurate than the causal ones.
The offline wavelet is the non-causal version of \(\mathcal{M}\) of Section \ref{sec-estimador-offline}.
The other two fit the same kind of spline to the whole curve, the tuned spline and the GCV spline, which differ in how the penalty parameter \(\lambda\) is chosen, as described next.

Apart from smooth-then-estimate and the GCV spline, which choose their smoothing parameter by GCV, every method has parameters that must be selected, and we do so on pilot samples.
In the simulation, this is done separately for each configuration, on 23 pilot replications generated independently of the 1000 evaluated, by minimizing the average risk estimated with the covariance penalty of \cite{efron_estimation_2004} from \(B=100\) bootstrap curves for \(t\geq t_{\mathrm{treat}}\).
The risk is computed from the pilot estimates and their bootstrap curves alone, so the true effect is not used in the selection, not even in the pilots.
For the \(\mathrm{CFATE}\), the smoothing is applied to the integrated curve as in Section \ref{sec-estimador-offline}, with the parameters selected separately by the same procedure.
This emulates an analyst who knows the kind of effect and noise to expect, and ensures that the causal estimators use no observation after the instant being estimated.
Section \ref{sec-simulacao-tempo-real} examines how the selection can be made from a single sample.

Candidates are kept deliberately simple.
Wavelets combine five families (\texttt{haar}, \texttt{db2}, \texttt{cdf53}, \texttt{cdf97} and \texttt{dd4}), four shrinkage rules (hard, soft, semisoft and SCAD), and a threshold given by the universal rule, scaled by a constant between 0 and 3.5, or by SURE.
The offline wavelet also chooses between smoothing the curve once or averaging eight shifted reconstructions, and the causal one the window length \(W\), between 32 and 256, and the number of windows averaged.
We do not select the number of decomposition levels, which follows the default of \texttt{rLifting}, nor the boundary treatment, which is symmetric reflection.
For the splines, only the parameter \(\lambda\) of the second-difference penalty is chosen, among 53 values between \(10^{-4}\) and \(10^{9}\).
The number of basis functions is fixed at \(T\), one per time point, so that the smoothness is controlled by the penalty alone, in the spirit of penalized splines (see \cite{eilers_flexible_1996}).
Finally, for the EWMA, only the weight \(w\) is selected.

Simultaneous \(95\%\) bands follow Section \ref{sec-bootstrap-ic}, computed from \(B=500\) resamples of the individuals, whose pointwise estimates are not smoothed.
The unsmoothed estimate is accompanied by its own band, \(\hat{\theta}\pm q_{0,k}\), and for the smoothed estimates we report both the centered and the widened bands.
For the tuned spline and smooth-then-estimate, we also report FFSCB, the analytical band of \cite{ecker_causal_2024} based on \cite{lieblFastFairSimultaneous2023}, to compare it with our bands in scenarios where the true effect departs from the regularity it assumes.

\subsection{Results}\label{sec-simulacao-resultados}

The main results of the simulation studies described in Sections \ref{sec-simulacao-desenho} and \ref{sec-simulacao-metodos} are summarized in Tables \ref{tab:main-fate} and \ref{tab:main-cobertura}.
Table \ref{tab:main-fate} reports the NRMSE of the \(\mathrm{FATE}\) for each effect, and Table \ref{tab:main-cobertura} the simultaneous coverage of the bands, averaged over the four effects.
The bias, the coverage and the width of each band, by effect and in all scenarios, are given in Section S2 of the Supplementary Material.
The bias was small in all settings.
Over the 72 settings, its mean absolute value was at most 0.004 for all methods except the causal wavelet, for which it was 0.008.

\begin{table}[p]
\centering
{\renewcommand{\baselinestretch}{1}\footnotesize\setlength{\tabcolsep}{4pt}\renewcommand{\arraystretch}{0.92}
\caption{NRMSE (\%) of the \(\mathrm{FATE}\) estimates. Each entry reports \((\kappa_{\mathrm{w}},\kappa_{\mathrm{c}})=(0,2)/(2,0)/(2,2)\). Bold marks the smallest error among the non-causal and among the causal methods in each noise setting.}\label{tab:main-fate}
\begin{tabular}{llcccc}
\toprule
& Method & Sigmoid & Bumps & Doppler & Step\\
\midrule
\multicolumn{6}{l}{\textbf{\(N=1000\), \(T=256\)}}\\
& Unsmoothed & 2.36/2.43/3.42 & 1.04/1.07/1.51 & 1.87/1.93/2.72 & 2.19/2.26/3.17\\
\multirow{4}{*}{\rotatebox[origin=c]{90}{\scriptsize Non-causal}} & Offline wavelet & \textbf{2.00}/1.00/2.22 & \textbf{1.01}/\textbf{0.79}/\textbf{1.29} & \textbf{1.85}/\textbf{1.31}/\textbf{2.28} & \textbf{1.97}/\textbf{0.80}/\textbf{2.13}\\
 & Tuned spline & 2.11/\textbf{0.64}/\textbf{2.19} & 1.04/1.05/1.49 & 1.87/1.66/2.52 & 2.20/2.19/3.12\\
 & GCV spline & 2.32/0.66/2.30 & 1.04/1.06/1.50 & 1.87/1.68/2.54 & 3.74/3.68/4.28\\
 & Smooth-then-estimate & 2.32/3.47/2.28 & 1.46/10.77/9.15 & 2.23/11.59/10.61 & 3.69/9.64/7.26\\
\cmidrule(lr){2-6}
\multirow{3}{*}{\rotatebox[origin=c]{90}{\scriptsize Causal}} & Causal wavelet & \textbf{2.20}/1.63/\textbf{2.81} & \textbf{1.03}/\textbf{0.90}/\textbf{1.37} & \textbf{1.87}/\textbf{1.82}/\textbf{2.63} & \textbf{1.97}/\textbf{1.02}/\textbf{2.29}\\
 & Causal spline & 2.36/\textbf{1.42}/\textbf{2.81} & 1.04/1.07/1.51 & \textbf{1.87}/1.91/2.70 & 2.19/2.21/3.14\\
 & EWMA & 2.35/1.84/2.97 & 1.04/1.07/1.51 & \textbf{1.87}/1.93/2.72 & 2.19/2.19/3.12\\
\midrule
\multicolumn{6}{l}{\textbf{\(N=1000\), \(T=1024\)}}\\
& Unsmoothed & 2.35/2.43/3.40 & 1.04/1.08/1.51 & 1.86/1.93/2.69 & 2.18/2.26/3.16\\
\multirow{4}{*}{\rotatebox[origin=c]{90}{\scriptsize Non-causal}} & Offline wavelet & 2.18/0.47/2.18 & \textbf{1.02}/\textbf{0.59}/\textbf{1.18} & \textbf{1.83}/\textbf{0.76}/\textbf{1.97} & \textbf{2.03}/\textbf{0.47}/\textbf{2.07}\\
 & Tuned spline & \textbf{2.09}/\textbf{0.35}/\textbf{2.11} & 1.04/0.77/1.30 & 1.85/0.95/2.08 & 2.18/1.96/2.94\\
 & GCV spline & 2.34/0.36/2.30 & 1.04/0.79/1.31 & 1.85/0.95/2.08 & 2.65/2.36/3.22\\
 & Smooth-then-estimate & 2.34/1.81/2.30 & 1.09/4.29/4.17 & 1.85/6.13/5.46 & 2.67/6.84/5.32\\
\cmidrule(lr){2-6}
\multirow{3}{*}{\rotatebox[origin=c]{90}{\scriptsize Causal}} & Causal wavelet & \textbf{2.31}/0.93/\textbf{2.57} & \textbf{1.03}/\textbf{0.84}/\textbf{1.31} & \textbf{1.86}/\textbf{1.61}/\textbf{2.47} & \textbf{2.04}/\textbf{0.67}/\textbf{2.12}\\
 & Causal spline & 2.35/\textbf{0.87}/\textbf{2.57} & 1.04/1.02/1.47 & \textbf{1.86}/1.64/2.50 & 2.18/2.11/3.05\\
 & EWMA & 2.34/1.28/2.64 & 1.04/1.06/1.49 & \textbf{1.86}/1.78/2.59 & 2.18/2.08/3.03\\
\midrule
\multicolumn{6}{l}{\textbf{\(N=1000\), \(T=4096\)}}\\
& Unsmoothed & 2.31/2.43/3.39 & 1.03/1.08/1.50 & 1.83/1.93/2.68 & 2.15/2.26/3.15\\
\multirow{4}{*}{\rotatebox[origin=c]{90}{\scriptsize Non-causal}} & Offline wavelet & 2.22/0.35/2.12 & \textbf{1.01}/\textbf{0.37}/\textbf{1.08} & \textbf{1.81}/\textbf{0.47}/\textbf{1.87} & \textbf{2.07}/\textbf{0.28}/\textbf{2.02}\\
 & Tuned spline & \textbf{2.08}/\textbf{0.19}/\textbf{2.09} & 1.03/0.44/1.12 & 1.83/0.52/1.90 & 2.15/1.50/2.64\\
 & GCV spline & 2.31/0.20/2.29 & 1.03/0.45/1.12 & 1.83/0.53/1.90 & 2.28/1.62/2.71\\
 & Smooth-then-estimate & 2.31/0.98/2.29 & 1.03/2.42/2.37 & 1.83/3.17/2.87 & 2.29/4.87/4.05\\
\cmidrule(lr){2-6}
\multirow{3}{*}{\rotatebox[origin=c]{90}{\scriptsize Causal}} & Causal wavelet & \textbf{2.29}/0.59/2.43 & \textbf{1.02}/\textbf{0.71}/\textbf{1.24} & \textbf{1.83}/1.21/2.22 & \textbf{2.08}/\textbf{0.41}/\textbf{2.07}\\
 & Causal spline & 2.31/\textbf{0.51}/\textbf{2.42} & 1.03/0.79/1.30 & \textbf{1.83}/\textbf{1.13}/\textbf{2.17} & 2.15/1.84/2.86\\
 & EWMA & 2.31/0.84/2.45 & 1.03/0.90/1.38 & \textbf{1.83}/1.40/2.32 & 2.15/1.73/2.78\\
\midrule
\multicolumn{6}{l}{\textbf{\(N=4000\), \(T=256\)}}\\
& Unsmoothed & 1.15/1.21/1.68 & 0.51/0.53/0.74 & 0.91/0.96/1.34 & 1.07/1.12/1.56\\
\multirow{4}{*}{\rotatebox[origin=c]{90}{\scriptsize Non-causal}} & Offline wavelet & \textbf{0.98}/0.41/\textbf{1.08} & \textbf{0.50}/\textbf{0.42}/\textbf{0.65} & \textbf{0.90}/\textbf{0.69}/\textbf{1.14} & \textbf{0.95}/\textbf{0.37}/\textbf{1.02}\\
 & Tuned spline & 1.05/\textbf{0.35}/1.09 & 0.51/0.53/0.74 & 0.91/0.88/1.28 & 1.08/1.12/1.56\\
 & GCV spline & 1.13/0.36/1.13 & 0.51/0.53/0.74 & 0.91/0.89/1.28 & 3.18/3.21/3.40\\
 & Smooth-then-estimate & 1.13/3.46/1.12 & 1.14/10.77/9.10 & 1.53/11.58/10.48 & 3.15/9.63/7.00\\
\cmidrule(lr){2-6}
\multirow{3}{*}{\rotatebox[origin=c]{90}{\scriptsize Causal}} & Causal wavelet & \textbf{1.06}/0.86/\textbf{1.38} & \textbf{0.50}/\textbf{0.46}/\textbf{0.69} & \textbf{0.91}/\textbf{0.95}/\textbf{1.33} & \textbf{0.94}/\textbf{0.44}/\textbf{1.06}\\
 & Causal spline & 1.15/\textbf{0.79}/1.41 & 0.51/0.53/0.74 & \textbf{0.91}/0.96/\textbf{1.33} & 1.07/1.12/1.56\\
 & EWMA & 1.15/1.07/1.54 & 0.51/0.53/0.74 & \textbf{0.91}/0.96/1.34 & 1.07/1.12/1.56\\
\midrule
\multicolumn{6}{l}{\textbf{\(N=4000\), \(T=1024\)}}\\
& Unsmoothed & 1.16/1.21/1.69 & 0.52/0.54/0.75 & 0.92/0.96/1.34 & 1.08/1.12/1.57\\
\multirow{4}{*}{\rotatebox[origin=c]{90}{\scriptsize Non-causal}} & Offline wavelet & 1.08/0.28/1.10 & \textbf{0.51}/\textbf{0.32}/\textbf{0.60} & \textbf{0.91}/\textbf{0.41}/\textbf{0.99} & \textbf{1.00}/\textbf{0.23}/\textbf{1.01}\\
 & Tuned spline & \textbf{1.07}/\textbf{0.19}/\textbf{1.08} & 0.52/0.43/0.68 & 0.92/0.51/1.05 & 1.08/1.09/1.54\\
 & GCV spline & 1.16/\textbf{0.19}/1.14 & 0.52/0.45/0.69 & 0.92/0.52/1.06 & 1.84/1.84/2.15\\
 & Smooth-then-estimate & 1.16/1.80/1.14 & 0.61/4.28/4.06 & 0.92/6.13/5.20 & 1.87/6.84/4.96\\
\cmidrule(lr){2-6}
\multirow{3}{*}{\rotatebox[origin=c]{90}{\scriptsize Causal}} & Causal wavelet & \textbf{1.14}/0.56/1.32 & \textbf{0.51}/\textbf{0.43}/\textbf{0.66} & \textbf{0.92}/\textbf{0.87}/\textbf{1.27} & \textbf{1.01}/\textbf{0.27}/\textbf{1.02}\\
 & Causal spline & 1.16/\textbf{0.49}/\textbf{1.29} & 0.52/0.52/0.74 & \textbf{0.92}/\textbf{0.87}/1.28 & 1.08/1.10/1.55\\
 & EWMA & 1.16/0.77/1.39 & 0.52/0.54/0.75 & \textbf{0.92}/0.95/1.33 & 1.08/1.09/1.54\\
\midrule
\multicolumn{6}{l}{\textbf{\(N=4000\), \(T=4096\)}}\\
& Unsmoothed & 1.16/1.21/1.69 & 0.52/0.54/0.75 & 0.92/0.96/1.34 & 1.08/1.13/1.57\\
\multirow{4}{*}{\rotatebox[origin=c]{90}{\scriptsize Non-causal}} & Offline wavelet & 1.12/0.15/1.08 & \textbf{0.51}/\textbf{0.18}/\textbf{0.54} & \textbf{0.91}/\textbf{0.25}/\textbf{0.94} & \textbf{1.04}/\textbf{0.13}/\textbf{1.00}\\
 & Tuned spline & \textbf{1.07}/\textbf{0.10}/\textbf{1.07} & 0.52/0.25/0.57 & 0.92/0.28/0.96 & 1.08/0.98/1.47\\
 & GCV spline & 1.16/0.11/1.15 & 0.52/0.25/0.57 & 0.92/0.28/0.96 & 1.32/1.18/1.61\\
 & Smooth-then-estimate & 1.16/0.97/1.15 & 0.52/2.42/2.18 & 0.92/3.17/2.38 & 1.33/4.86/3.58\\
\cmidrule(lr){2-6}
\multirow{3}{*}{\rotatebox[origin=c]{90}{\scriptsize Causal}} & Causal wavelet & \textbf{1.15}/0.38/1.24 & \textbf{0.52}/\textbf{0.38}/\textbf{0.64} & \textbf{0.92}/0.66/1.14 & \textbf{1.05}/\textbf{0.16}/\textbf{1.02}\\
 & Causal spline & 1.16/\textbf{0.29}/\textbf{1.22} & \textbf{0.52}/0.43/0.68 & \textbf{0.92}/\textbf{0.63}/\textbf{1.12} & 1.08/1.05/1.52\\
 & EWMA & 1.16/0.52/1.27 & \textbf{0.52}/0.50/0.72 & \textbf{0.92}/0.80/1.23 & 1.08/1.04/1.51\\
\bottomrule
\end{tabular}}
\end{table}

\renewcommand{\topfraction}{0.9}\renewcommand{\textfraction}{0.1}
\begin{table}[!t]
\centering
{\renewcommand{\baselinestretch}{1}\footnotesize\setlength{\tabcolsep}{5pt}\renewcommand{\arraystretch}{0.95}
\caption{Simultaneous coverage (\%) of the 95\% bands for the \(\mathrm{FATE}\), averaged over the four effects. Each entry reports \((\kappa_{\mathrm{w}},\kappa_{\mathrm{c}})=(0,2)/(2,0)/(2,2)\). Unsmoothed refers to the band \(\hat{\theta}\pm q_{0,k}\). FFSCB was computed only for the tuned spline and smooth-then-estimate. Bold marks averages below 93 or above 99.}\label{tab:main-cobertura}
\begin{tabular}{llccc}
\toprule
& Method & \(T=256\) & \(T=1024\) & \(T=4096\)\\
\midrule
\multicolumn{5}{l}{\textbf{\(N=1000\)}}\\
& Unsmoothed & 94.1/93.9/94.5 & 94.7/94.6/95.7 & 95.2/95.7/95.5\\
\cmidrule(lr){2-5}
\multirow{7}{*}{\rotatebox[origin=c]{90}{Centered}} & Offline wavelet & 98.4/\textbf{99.9}/\textbf{99.9} & 98.9/\textbf{100.0}/\textbf{100.0} & 97.7/\textbf{100.0}/\textbf{100.0}\\
 & Tuned spline & 95.6/98.2/98.2 & 96.4/99.0/98.8 & 97.0/\textbf{99.5}/\textbf{99.3}\\
 & GCV spline & 95.2/97.8/98.0 & 95.0/\textbf{99.7}/\textbf{99.1} & 95.5/\textbf{99.8}/\textbf{99.5}\\
 & Smooth-then-estimate & 95.6/98.1/97.8 & 95.1/\textbf{100.0}/\textbf{99.5} & 95.5/\textbf{100.0}/\textbf{99.9}\\
 & Causal wavelet & 97.3/\textbf{99.6}/\textbf{99.4} & 97.3/\textbf{99.9}/\textbf{99.7} & 96.3/\textbf{99.8}/\textbf{100.0}\\
 & Causal spline & 94.1/96.3/96.7 & 94.7/98.2/98.4 & 95.2/98.5/98.8\\
 & EWMA & 94.2/95.5/96.2 & 95.0/98.2/98.3 & 95.6/98.5/98.8\\
\cmidrule(lr){2-5}
\multirow{7}{*}{\rotatebox[origin=c]{90}{Widened}} & Offline wavelet & 94.1/94.3/94.5 & 94.7/94.7/95.7 & 95.2/95.8/95.5\\
 & Tuned spline & 94.1/94.1/94.5 & 94.7/94.9/95.7 & 95.2/96.1/95.5\\
 & GCV spline & 94.1/94.3/94.5 & 94.7/94.9/95.7 & 95.2/96.2/95.5\\
 & Smooth-then-estimate & 94.1/96.5/95.2 & 94.7/96.7/96.1 & 95.2/97.0/95.5\\
 & Causal wavelet & 94.1/94.0/94.5 & 94.7/95.0/95.7 & 95.2/96.3/95.5\\
 & Causal spline & 94.1/93.9/94.5 & 94.7/94.7/95.7 & 95.2/95.8/95.5\\
 & EWMA & 94.1/93.9/94.5 & 94.7/94.6/95.7 & 95.2/95.8/95.5\\
\cmidrule(lr){2-5}
 & FFSCB, tuned spline & 96.0/\textbf{91.8}/95.2 & 97.1/\textbf{56.4}/\textbf{71.4} & 97.0/\textbf{48.0}/\textbf{71.5}\\
 & FFSCB, smooth-then-estimate & \textbf{25.0}/\textbf{0.0}/\textbf{23.9} & \textbf{69.1}/\textbf{0.0}/\textbf{23.9} & \textbf{73.3}/\textbf{0.0}/\textbf{24.1}\\
\midrule
\multicolumn{5}{l}{\textbf{\(N=4000\)}}\\
& Unsmoothed & 95.8/93.7/95.3 & 94.1/94.3/94.8 & 95.6/95.7/95.4\\
\cmidrule(lr){2-5}
\multirow{7}{*}{\rotatebox[origin=c]{90}{Centered}} & Offline wavelet & 98.5/\textbf{99.9}/\textbf{99.6} & 98.1/\textbf{100.0}/\textbf{99.9} & 98.4/\textbf{100.0}/\textbf{100.0}\\
 & Tuned spline & 96.7/97.4/97.7 & 95.9/\textbf{99.4}/\textbf{99.2} & 97.2/\textbf{99.0}/98.8\\
 & GCV spline & 95.9/97.5/97.6 & 95.2/\textbf{99.5}/\textbf{99.2} & 96.1/\textbf{99.6}/\textbf{99.2}\\
 & Smooth-then-estimate & 95.9/97.7/97.9 & 95.5/\textbf{99.7}/99.0 & 96.1/\textbf{100.0}/\textbf{99.8}\\
 & Causal wavelet & 97.7/98.7/98.5 & 96.3/\textbf{99.9}/\textbf{99.5} & 96.3/\textbf{100.0}/\textbf{99.9}\\
 & Causal spline & 95.8/95.3/96.8 & 94.1/97.9/97.9 & 95.6/98.4/98.8\\
 & EWMA & 95.8/95.3/96.4 & 94.2/97.0/97.0 & 95.7/98.1/98.4\\
\cmidrule(lr){2-5}
\multirow{7}{*}{\rotatebox[origin=c]{90}{Widened}} & Offline wavelet & 95.8/93.8/95.3 & 94.1/94.7/94.8 & 95.6/96.0/95.4\\
 & Tuned spline & 95.8/93.8/95.3 & 94.1/94.6/94.8 & 95.6/96.2/95.4\\
 & GCV spline & 95.8/93.9/95.3 & 94.1/94.8/94.8 & 95.6/96.3/95.4\\
 & Smooth-then-estimate & 95.8/96.6/95.9 & 94.1/97.0/95.2 & 95.6/97.3/95.7\\
 & Causal wavelet & 95.8/93.8/95.3 & 94.1/94.5/94.8 & 95.6/96.1/95.4\\
 & Causal spline & 95.8/93.7/95.3 & 94.1/94.3/94.8 & 95.6/95.8/95.4\\
 & EWMA & 95.8/93.7/95.3 & 94.1/94.3/94.8 & 95.6/95.7/95.4\\
\cmidrule(lr){2-5}
 & FFSCB, tuned spline & 96.8/94.8/97.0 & 96.5/\textbf{70.0}/93.5 & 97.8/\textbf{29.1}/\textbf{72.2}\\
 & FFSCB, smooth-then-estimate & \textbf{24.1}/\textbf{0.0}/\textbf{24.2} & \textbf{49.7}/\textbf{0.0}/\textbf{23.9} & \textbf{73.9}/\textbf{0.0}/\textbf{24.4}\\
\bottomrule
\end{tabular}}
\end{table}

Smoothing the pointwise estimate reduces its error in most settings, and the reduction depends strongly on the noise.
Relative to the unsmoothed estimate, the offline wavelet lowers the NRMSE by 21\% to 88\% with white noise only, by 12\% to 37\% with both noises and by only 1\% to 15\% with correlated noise only.
This is consistent with the correlated component being a smooth process, which a smoother cannot tell apart from the effect.
The offline and causal wavelets, the causal spline and the EWMA were never worse than the unsmoothed estimate in the 72 settings.
The GCV spline was worse in 16 of them, all in \textit{Step}, and the tuned spline in two, both in \textit{Step} with correlated noise only and \(T=256\).

Smooth-then-estimate, in contrast, was worse than the unsmoothed estimate in 51 of the 72 settings.
Its error was up to 20 times that of the GCV spline, which applies the same kind of smoother after the estimation.
Smooth-then-estimate and the GCV spline were equivalent, with error ratios of at most 1.02, in 24 settings: \textit{Sigmoid} with both noises or correlated noise only, and, with correlated noise only, \textit{Step}, \textit{Doppler} for \(T\geq 1024\) and \textit{Bumps} for \(T=4096\).
This is consistent with the oversmoothing discussed in the Introduction, since a parameter suited to an individual trajectory does not suit the average effect.
Moreover, while the error of the other methods is roughly halved when \(N\) goes from 1000 to 4000, except for the splines in \textit{Step}, that of smooth-then-estimate remains nearly unchanged with white noise only in all four effects, which suggests that it is dominated by bias.

Comparing wavelets and splines, the offline wavelet is the most accurate non-causal method in \textit{Bumps}, \textit{Doppler} and \textit{Step} under the three noise settings.
Its advantage over the best spline is 4\% to 16\% in \textit{Bumps} and 2\% to 12\% in \textit{Doppler} with both noises, 19\% to 39\% and 11\% to 28\% with white noise only, and 1\% to 3\% with correlated noise only.
In \textit{Step}, the error of the best spline is 31\% to 53\% above that of the offline wavelet with both noises, 4\% to 14\% above with correlated noise only, and 2.7 to 7.5 times as large with white noise only.
In \textit{Sigmoid}, the smoothest effect, the splines and the offline wavelet are within 3\% of each other with both noises, while the splines are better by 15\% to 46\% with white noise only.
With correlated noise only, the difference is at most 8\%.

Among the causal methods, the comparison is similar.
In \textit{Bumps}, the error of the better of the causal spline and the EWMA is 5\% to 12\% above that of the causal wavelet with both noises, 11\% to 21\% with white noise only and at most 2\% with correlated noise only.
In \textit{Step}, the corresponding differences are 34\% to 51\%, between 2 and 6.5 times, and 3\% to 14\%.
In \textit{Sigmoid}, the causal spline is better by 6\% to 23\% with white noise only and equivalent to the causal wavelet otherwise, within 8\%.
In \textit{Doppler}, the causal wavelet is equal or better for \(T=256\) and \(T=1024\), whereas for \(T=4096\) the causal spline is better by 2\% to 7\% when the noise has a white component.
In \textit{Step}, and in \textit{Bumps} with \(T=256\) when the noise has a white component, the causal wavelet is even more accurate than the non-causal splines.

Requiring the smoothing to be causal has a cost, which can be measured against the offline wavelet.
This benchmark uses observations after \(t_k\), so it cannot be applied as the data arrive and, with time-varying treatments or confounders, it would mix into the estimate at \(t_k\) effects that are identified only under conditions on later times.
With both noises, the error of the causal wavelet is 1\% to 28\% larger than that of the offline wavelet, against at most 10\% with correlated noise only and 10\% to 164\% with white noise only.
On average, the difference is smallest in \textit{Step} and largest in \textit{Sigmoid} and \textit{Doppler}.
In exchange, the causal wavelet can be used in real time and still lowers the error of the unsmoothed estimate, which is also available in real time, by 1\% to 35\% with both noises, by 1\% to 86\% with white noise only, and by at most 12\% with correlated noise only.

Regarding the bands, the band of the unsmoothed estimate has coverage close to the nominal level, between 93.7\% and 95.8\%, and the widened band behaves like it: apart from smooth-then-estimate, its coverage differs from that of the unsmoothed band by at most 1.7 points.
The centered band is conservative.
Its coverage ranged from 92.9\% to 100\%, and for the wavelets the average was at least 98.5\% whenever the noise had a white component.
For the wavelets, the tuned spline, the causal spline and the EWMA, it was on average 16\% to 23\% wider than the widened band, against 83\% for the GCV spline and 232\% for smooth-then-estimate.
Thus, as anticipated in Section \ref{sec-bootstrap-ic}, the centered band follows the shape of the smoothed curve at the price of a larger width, while the widened band keeps the level of the unsmoothed band.
The FFSCB band of smooth-then-estimate covered 0\% in all settings with white noise only, in \textit{Bumps}, \textit{Doppler} and \textit{Step} with both noises, and in \textit{Step} with correlated noise only.
For the tuned spline, the FFSCB band covered between 90.4\% and 98.9\% in \textit{Sigmoid}, \textit{Bumps} and \textit{Doppler} with both noises or correlated noise only, and in \textit{Step} with correlated noise only.
Its coverage dropped to 0.0\% in \textit{Step} for \(T=4096\) when the noise had a white component, and with white noise only it also dropped in \textit{Sigmoid}, \textit{Bumps} and \textit{Doppler}, to 89.1\%, 6.7\% and 19.4\%.

For the \(\mathrm{CFATE}\), in which the smoothing is optional, the error of the smoothed estimates was close to that of the unsmoothed one in all scenarios, with ratios between 0.965 and 1.005, except for smooth-then-estimate, whose ratio exceeded 1.005 in 33 of the 72 settings.
Integration may already attenuate much of the noise, so that the benefit of the smoothing is mainly the functional treatment of the curve.
Coverage was close to the nominal level for all methods, between 92.8\% and 98.8\% for the centered band and between 92.9\% and 97.2\% for the widened band.

In an additional experiment with 200 replications, \(T=1024\) and both noises, the covariate \(X_6\) was omitted from the estimator, although it was used to generate the data.
Since \(X_6\) increases the probability of treatment, with coefficient 0.510 in Equation \eqref{eq:propensao}, and the effect varies with it, omitting it is expected to leave an unadjusted difference between the treated and control groups, and thus to bias the estimate.
The results agree with this: the bias increased to about 0.05 in \textit{Sigmoid} and 0.12 in \textit{Step}, and for \(N=4000\) the coverage of the widened band fell from 95.5\% to 78.0\% in \textit{Sigmoid} and to 89.0\% in \textit{Step}, in a similar way for the smoothed and unsmoothed estimates (Section S2).

\subsection{Real-time procedure}\label{sec-simulacao-tempo-real}

In this subsection, we compare two modes of the causal wavelet for real-time use.
In Mode A, the configuration is the one selected on the pilot replications, as described in Section \ref{sec-simulacao-metodos}, which emulates an analyst who knows the kind of effect and noise to expect.
In Mode B, the configuration is selected once, using only the data observed up to an instant \(t_s\), and is then kept fixed.
The selection uses the same candidates and the same risk criterion as in Section \ref{sec-simulacao-metodos}, computed from \(100\) resamples of the individuals restricted to the instants up to \(t_s\), and it does not use the true effect.
Until \(t_s\), Mode B reports the unsmoothed estimate.
We take \(t_s\) at \(25\%\) and \(50\%\) of the post-treatment period.

We evaluate both modes in a simulation that uses the first 200 replications of the main simulation, described in Section \ref{sec-simulacao-desenho}.
We use \(N=1000\), \(T=1024\), both noise components, and the four effects.
By construction, Mode A coincides with the causal wavelet of Section \ref{sec-simulacao-resultados} on those replications, so the two give the same results up to numerical error.
The errors are computed over the instants after \(t_s\), where Mode B uses its fixed configuration, and over the whole post-treatment period, where Mode B is unsmoothed until \(t_s\).

Table \ref{tab:tempo-real} shows that Mode B had a larger error than Mode A, by \(1.3\%\) to \(9.2\%\) after \(t_s\) and by \(3.5\%\) to \(29.5\%\) over the whole period.
After \(t_s\), the difference was smaller with \(t_s\) at \(50\%\) (\(1.3\%\) to \(5.4\%\)) than at \(25\%\) (\(3.5\%\) to \(9.2\%\)), which is consistent with the selection needing enough observed instants to choose the wavelet parameters well.
Over the whole period, the difference also reflects the stretch in which Mode B is unsmoothed, which is longer with \(t_s\) at \(50\%\).
Compared with the unsmoothed estimate, Mode B with \(t_s\) at \(50\%\) reduced the error in every effect, by \(11\%\) to \(32\%\) after \(t_s\) (\(5\%\) to \(14\%\) over the whole period).
With \(t_s\) at \(25\%\), the reductions ranged from \(2\%\) to \(28\%\) after \(t_s\) (\(1\%\) to \(20\%\) over the whole period).
The weakest case was \textit{Doppler} with \(t_s\) at \(25\%\), where the two were essentially tied.
The widened band had the same coverage in both modes, \(95.0\%\) after \(t_s\) and \(96.5\%\) over the whole period.
The centered band covered between \(98.5\%\) and \(100\%\) of the replications.

For the \(\mathrm{CFATE}\), whose smoothing is optional, Mode B was within \(1\%\) of the unsmoothed estimate with \(t_s\) at \(50\%\).
With \(t_s\) at \(25\%\), it was \(15\%\) and \(12\%\) worse in \textit{Step} and \textit{Doppler}, where the unsmoothed \(\mathrm{CFATE}\) is preferable.
If the functional representation of the curve is still needed, the wavelet estimator can be used with the threshold set to zero, which writes the curve in the wavelet basis without discarding any detail and is equivalent to not smoothing.

Each new instant, from the pointwise estimate to the bands, took a median of \(0.50\) ms with \(N=1000\) and \(2.1\) ms with \(N=4000\), of which \(0.03\) to \(0.06\) ms were the smoothing, and the largest value observed was \(25.4\) ms.
These times indicate that the estimate and its simultaneous bands can be updated as each instant is observed, provided that the interval between observations is longer than the update time.
The single selection took a median of \(5\) to \(35\) s with \(t_s\) at \(25\%\) and \(10\) to \(57\) s at \(50\%\), for \(T\) from \(256\) to \(4096\), and at most \(70\) s, on one processor core.
The times were measured over 20 replications on an Intel Core i5-13420H with 12 logical processors, using \texttt{R} 4.6.1 and \texttt{rLifting} 1.0.0.

\begin{table}[!t]
\centering
{\renewcommand{\baselinestretch}{1}\footnotesize\setlength{\tabcolsep}{5pt}\renewcommand{\arraystretch}{0.95}
\caption{NRMSE (\%) of the \(\mathrm{FATE}\) estimates in the real-time simulation, over 200 replications with \(N=1000\) and \(T=1024\). Errors are computed after \(t_s\) and over the whole post-treatment period, in which Mode B is unsmoothed until \(t_s\). Unsm. denotes the unsmoothed estimate.}\label{tab:tempo-real}
\begin{tabular}{llcccccc}
\toprule
& & \multicolumn{3}{c}{After \(t_s\)} & \multicolumn{3}{c}{Whole period}\\
\cmidrule(lr){3-5}\cmidrule(lr){6-8}
\(t_s\) & Effect & Unsm. & Mode A & Mode B & Unsm. & Mode A & Mode B\\
\midrule
\multirow{4}{*}{\(25\%\)} & Sigmoid & 3.39 & 2.51 & 2.60 & 3.41 & 2.59 & 2.85\\
 & Bumps & 1.51 & 1.29 & 1.34 & 1.51 & 1.31 & 1.39\\
 & Doppler & 2.69 & 2.42 & 2.64 & 2.70 & 2.48 & 2.67\\
 & Step & 3.15 & 2.10 & 2.26 & 3.17 & 2.10 & 2.55\\
\midrule
\multirow{4}{*}{\(50\%\)} & Sigmoid & 3.39 & 2.47 & 2.51 & 3.41 & 2.59 & 3.02\\
 & Bumps & 1.50 & 1.22 & 1.29 & 1.51 & 1.31 & 1.41\\
 & Doppler & 2.69 & 2.37 & 2.40 & 2.70 & 2.48 & 2.57\\
 & Step & 3.15 & 2.08 & 2.13 & 3.17 & 2.10 & 2.73\\
\bottomrule
\end{tabular}}
\end{table}

\renewcommand{\topfraction}{0.7}\renewcommand{\textfraction}{0.2}

%%%%%%%%%%%%%%%%%%%%%%%%%%%%%%%%%%%%%%%%%%%%
\section{Real data illustration}
%%%%%%%%%%%%%%%%%%%%%%%%%%%%%%%%%%%%%%%%%%%%

\label{sec-aplicacoes}

We applied the proposed methodology to the dynamic time-of-use electricity pricing trial of the \emph{Low Carbon London} project \citep{schofield2015lcl}, led by UK Power Networks.
The interest lies in how a tariff with varying prices changes the electricity consumption of households.

\subsection{Data and model}\label{sec-aplicacoes-dados}

The trial involved 5,567 households in the London area that were customers of EDF Energy and joined it voluntarily.
Among them, 1,122 opted into a dynamic time-of-use (dToU) tariff, in force throughout 2013, whereas the others remained on their existing non-dynamic (Std) tariffs.
Consumption was measured by smart meters at half-hour intervals, and for many households the records started some months before the trial.

The dToU tariff had three prices per kWh, namely a default of \pounds0.1176, a high price of \pounds0.6720 and a low price of \pounds0.0399.
Households were notified of price changes one day ahead.
Some price events, designed to represent the balancing of the electricity system, were scattered at random over the year, whereas others, designed to relieve constraints of the distribution network, targeted periods of peak demand, mostly in winter.
Overall, the high price applied to 4.5\% of the half-hours of 2013 and the low price to 9.5\%.

We used the public release of the data in the London Datastore \citep{ukpn2015lcl}, with 5,566 households, and retained those whose readings spanned the whole of 2013.
We also excluded the \emph{ACORN-} category, which contained only two households, both on the dToU tariff, so that positivity would not hold.
The final sample has \(N = 5,095\) households, of which 1,037 are on the dToU tariff, observed over \(T = 17,520\) half-hours.
Households are classified by ACORN, a socioeconomic classification of residential neighborhoods, as \emph{Affluent} (\(n = 1,970\)), \emph{Comfortable} (\(n = 1,407\)), \emph{Adversity} (\(n = 1,674\)) or \emph{ACORN-U}, the unclassified households (\(n = 44\)).
Within 2013, 0.16\% of the half-hourly readings of these households were missing.

The outcome \(Y_i(t_k)\) is the consumption of household \(i\), in kWh, during the \(k\)-th half-hour of 2013, and \(A_i = 1\) indicates the dToU tariff.
The treatment starts at the first instant of the grid, so that \(t_{\mathrm{treat}} = t_0\).
Besides the \(\mathrm{FATE}\), we estimate the \(\mathrm{FATT}\) and the \(\mathrm{FATC}\), which refer to the households that chose the dynamic tariff and to those that did not, and the \(\mathrm{FCATE}\) within the \emph{Affluent}, \emph{Comfortable} and \emph{Adversity} groups.
We do not report the latter for \emph{ACORN-U}, which gathers unclassified households and has only eight of them on the dToU tariff.
These households remain in the sample for the other estimands.

To read the estimated differences as effects of the tariff, we rely on the assumptions of Section \ref{sec-inferencia-causal-funcional}, which are usually strong and are even more demanding here because each household chose its own tariff.
Mean exchangeability requires the ACORN group and the consumption before 2013 to account for every difference between dToU and Std households that also affects consumption.
We further assume that households of any ACORN group and level of past consumption could have chosen either tariff (positivity), that the different non-dynamic tariffs of the Std households can be regarded as a single control condition (consistency), and that the tariff of a household does not change the consumption of the others (no interference).

Among these, positivity is the one that can be examined most directly.
Given the ACORN group and the past consumption, the estimated probability of the dToU tariff ranges from 0.004 to 0.309, and every dToU household has a past consumption, at each time of day, within the range observed among the Std households of its group.
Among the Std households of the three classified groups, 96.4\% have a past consumption within the range observed among the dToU households of their group at all times of day.
The overlap is weaker in \emph{ACORN-U}, which represents less than 1\% of the sample.
The available data thus provide no strong evidence that positivity is violated.

Three additional conditions concern the data at hand.
First, the households must not have changed their consumption in 2012 in anticipation of the tariff they would later have.
Second, whether a household or a half-hourly reading is left out of the analysis must be unrelated to how much electricity is consumed, once the tariff, the ACORN group and the past consumption are taken into account.
Third, the linear model below must be correct for the average consumption under each tariff.

The second condition can also be partly examined.
The exclusion for incomplete coverage affected 8.7\% of the Std households and 7.5\% of the dToU households, and the Spearman correlation between the proportion of missing readings of a household and its average consumption lies between \(-0.10\) and \(0.07\) across groups and tariffs.
These figures give no clear sign against the condition, although they cannot establish it.
Under all these conditions, the results apply to the households in the sample, whereas extending them to London households in general would also require that the volunteers react to the tariff as other similar households would, since the recruitment sought to represent London only in terms of ACORN groups \citep{schofield2015lcl}.

From July to December 2012, before the dynamic tariff came into effect, the households that later adopted it already consumed less than the others, with a difference weighted by ACORN group of \(-0.016\) kWh per half hour (95\% CI: \([-0.026,-0.008]\)).
For this reason, the covariates also summarize the consumption of each household in that period.
Since households with the same average consumption may differ in when they consume, we divide the day into six blocks of four hours, starting at midnight, and compute one summary for each of them,
\[
    x_{ib}
    =
    \frac{1}{|\mathcal{K}_{ib}|}
    \sum_{k\in\mathcal{K}_{ib}}
    \big\{Y_i(t_k)-\bar{Y}(t_k)\big\},
    \quad b=1,\ldots,6,
\]
where \(\mathcal{K}_{ib}\) contains the half-hours of block \(b\) from July to December 2012 in which household \(i\) has a reading, and \(\bar{Y}(t_k)\) is the average over the households observed at \(t_k\).
Comparing consumption at the same instants prevents households whose records begin in colder months from appearing to consume more, and the only household without a reading in one of the blocks receives its average over the whole period for that block.
The vector \(\mathbf{X}_i\) thus contains the indicators of the four ACORN groups and \(x_{i1},\ldots,x_{i6}\).

At each half-hour and for each tariff \(a\in\{0,1\}\), we fit the linear model of Section \ref{sec-estimador-pontual},
\[
    Y_i(t_k)
    =
    \mathbf{X}_i^{\mathsf{T}}\boldsymbol{\zeta}^{(a)}(t_k)
    +
    \epsilon_i^{(a)}(t_k)
    +
    \eta_{ik},
    \quad \text{for } A_i=a.
\]
Each ACORN group therefore has its own intercept, whereas the slopes of the consumption summaries are shared by all groups, since \emph{ACORN-U} has only eight households on the dToU tariff.
The coefficients are estimated by ordinary least squares from the households with a reading at \(t_k\), and the effect follows as in Equation \eqref{eq:fate_pontual},
\[
    \hat{\theta}(t_k)
    =
    \bar{\mathbf{X}}^{\mathsf{T}}
    \left(
    \hat{\boldsymbol{\zeta}}^{(1)}(t_k)
    -
    \hat{\boldsymbol{\zeta}}^{(0)}(t_k)
    \right),
\]
where \(\bar{\mathbf{X}}\) is the covariate mean of the whole target population, regardless of which households have a reading at \(t_k\).
The population consists of all households for the \(\mathrm{FATE}\), of those on each tariff for the \(\mathrm{FATT}\) and the \(\mathrm{FATC}\), and of a single group for the \(\mathrm{FCATE}\).

\subsection{Results}\label{sec-aplicacoes-resultados}

The unsmoothed estimate is reported alongside three smoothed versions of it.
The non-causal wavelet has its configuration selected on the complete curve of 2013.
In Mode A of the causal wavelet, the configuration is set in advance from knowledge of the problem, namely the \texttt{haar} wavelet, since the price events are step changes, the universal threshold with soft shrinkage, and a window of one week, \(W=336\).
In Mode B, it is selected on the first \(30\%\) of 2013, which ends at \(t_s\), and then kept fixed, and the unsmoothed estimate is reported until then.
The candidates and the risk criterion are those of Section \ref{sec-simulacao-metodos}, except that the window length \(W\) ranges from 64 to 2,048 half-hours.
In Mode B, a candidate with window length \(W\) only acts after \(W\) values have been observed, so that its risk is evaluated from that instant up to \(t_s\).
Since different window lengths are thus evaluated over different stretches, we compare the ratio between the risk of each candidate and that of the unsmoothed estimate over the same stretch.

The bands are computed from \(B=500\) resamples of the households.
The \(\mathrm{CFATE}\) is obtained by integrating \(\hat{\theta}\) and is represented in the wavelet basis selected for the \(\mathrm{FATE}\) with the threshold set to zero, so that no detail is discarded.
Since Mode B smooths only after \(t_s\), the versions are compared over the whole year and over the period after \(t_s\).

The price events offer the most direct evidence about the tariff.
For each price level, we average the difference between \(\hat{\theta}\) at the event half-hours and at the default-price half-hours of the same month and time of day, so that a difference between the two sets of households that is constant across these half-hours cancels.
In the unsmoothed estimate, the \(\mathrm{FATE}\) is lower by 0.0131 kWh per half hour (95\% simultaneous band for the two price levels: \([0.0111,0.0150]\)) when the price is high and higher by 0.0117 kWh (\([0.0098,0.0136]\)) when it is low.
Matching also on the type of day, weekday or weekend, gives similar values of \(-0.0125\) and \(0.0120\) kWh.
Both effects keep their signs in the period after \(t_s\), where the reduction under the high price is smaller, namely 0.0098 kWh.
The increase under the low price remains close to 0.010 kWh.
In the smoothed curves, the contrasts have the same signs and smaller magnitudes.
Over the whole year, the reduction under the high price ranges from 0.0081 to 0.0113 kWh and the increase under the low price from 0.0086 to 0.0095 kWh.
After \(t_s\), these ranges are 0.0066 to 0.0074 kWh and 0.0068 to 0.0081 kWh.

\begin{figure}[!htb]
    \centering
    \includegraphics[width=\textwidth]{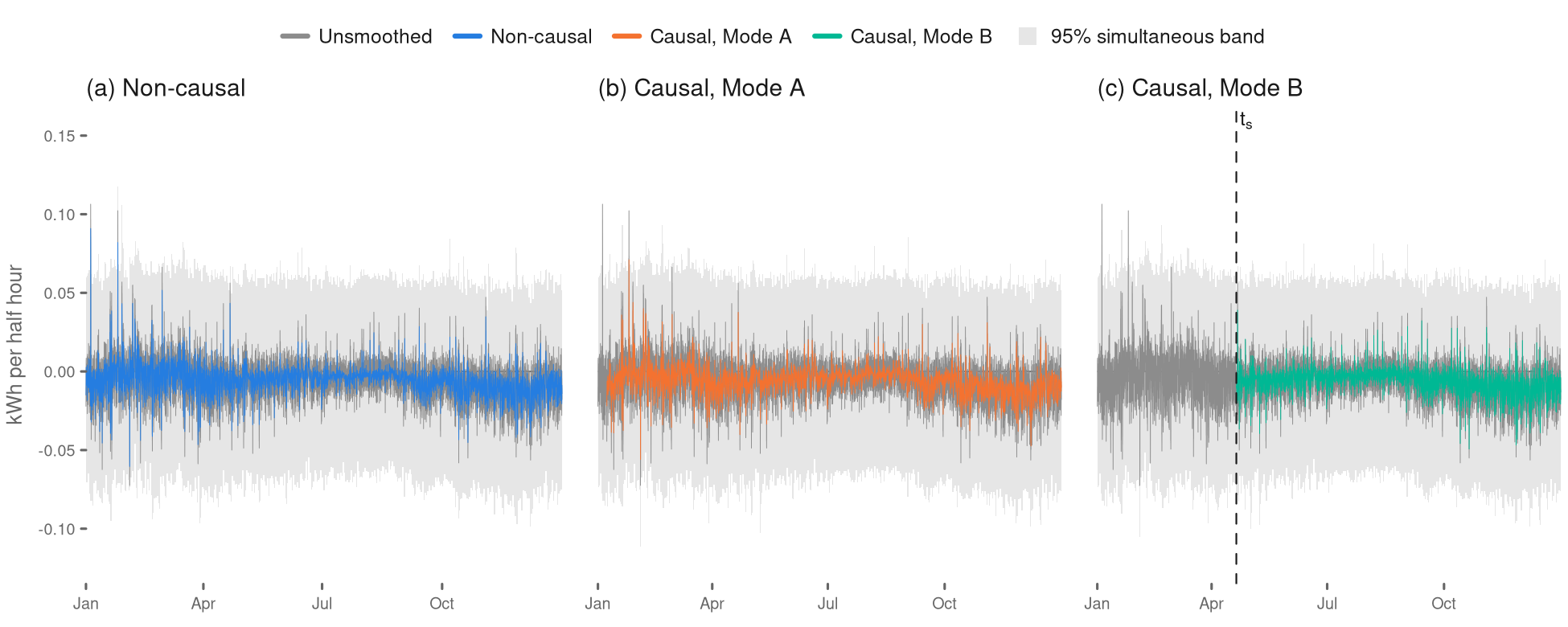}
    \caption{Estimated \(\mathrm{FATE}\) at each half-hour of 2013, in kWh per half hour, smoothed by the non-causal wavelet (a) and by the causal wavelet in Mode A (b) and in Mode B (c), each with its widened \(95\%\) simultaneous confidence band and with the unsmoothed estimate in gray, for \(N=5,095\) households.
    The causal versions start to smooth after the first window of one week in Mode A and after \(t_s\), indicated by the dashed vertical line, in Mode B.}
    \label{fig:lcl-fate}
\end{figure}

\begin{figure}[!htb]
    \centering
    \includegraphics[width=\textwidth]{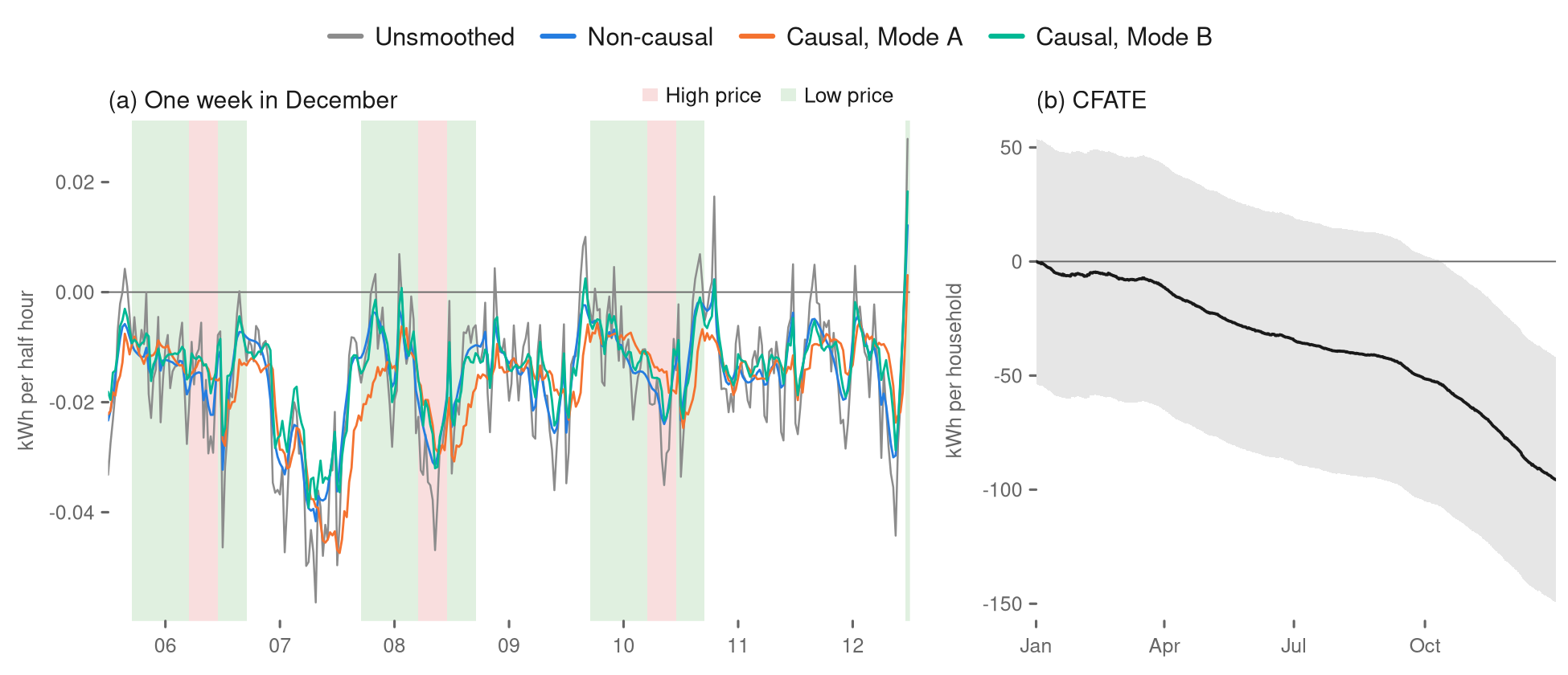}
    \caption{(a) Estimated \(\mathrm{FATE}\) from 6 to 12 December 2013, unsmoothed and smoothed by the three wavelet versions, in kWh per half hour.
    Among the weeks after \(t_s\) with both price levels, this one has the most half-hours away from the default price, and the half-hours with high or low price are shaded.
    (b) Estimated \(\mathrm{CFATE}\), in kWh per household, with its \(95\%\) simultaneous confidence band, for \(N=5,095\) households.}
    \label{fig:lcl-week}
\end{figure}

Figure \ref{fig:lcl-fate} displays the estimated \(\mathrm{FATE}\) at every half-hour of 2013, and Figure \ref{fig:lcl-week} a closer view of one week together with the accumulation of the effect over the year.
At individual half-hours, the effect is small relative to its uncertainty, since the unsmoothed band has an average width of 0.103 kWh per half hour and excludes zero at less than \(0.3\%\) of the instants.
The smoothed curves of the non-causal, Mode A and Mode B versions remain inside the unsmoothed band at every instant, so that their widened bands coincide with it.
After \(t_s\), their average distances from the unsmoothed estimate are 0.004, 0.006 and 0.005 kWh per half hour, respectively.
The accumulated effect is clearer, with a \(\mathrm{CFATE}\) of \(-96\) kWh per household at the end of the year (95\% simultaneous band: \([-149,-42]\)), and its band remains below zero from the 285th day onwards.
Accumulated from \(t_s\) onwards, the effect is \(-77\) kWh (\([-117,-38]\)).

The curves of the \(\mathrm{FATT}\) and the \(\mathrm{FATC}\) follow that of the \(\mathrm{FATE}\) closely, with correlations of 0.93 and above 0.99 with it.
Their annual \(\mathrm{CFATE}\) values are \(-87\) kWh (\([-131,-43]\)) and \(-98\) kWh (\([-156,-40]\)).
Across ACORN groups, the point estimates of the annual effect are \(-163\) kWh (\([-255,-70]\)) for \emph{Affluent}, \(-34\) kWh (\([-117,49]\)) for \emph{Comfortable} and \(-70\) kWh (\([-137,-3]\)) for \emph{Adversity}.
Since these bands overlap, the differences among groups should be interpreted with caution.
The \(\mathrm{CFATE}\) was smoothed with the threshold set to zero, and its values were therefore the same in all versions.

The contrasts in the price events keep their signs in every version, for the \(\mathrm{FATT}\), the \(\mathrm{FATC}\) and the three groups.
In the smoothed curves of the \(\mathrm{FATT}\) and the \(\mathrm{FATC}\), the reductions under the high price range from 0.0078 to 0.0117 kWh per half hour and the increases under the low price from 0.0084 to 0.0104 kWh.
In the unsmoothed estimates for \emph{Affluent}, \emph{Comfortable} and \emph{Adversity}, the reductions are 0.0154, 0.0143 and 0.0093 kWh and the increases are 0.0109, 0.0146 and 0.0107 kWh.
In the smoothed curves, the reductions range from 0.0086 to 0.0115, from 0.0070 to 0.0110 and from 0.0029 to 0.0069 kWh, and the increases from 0.0064 to 0.0074, from 0.0088 to 0.0102 and from 0.0062 to 0.0079 kWh, respectively.

The adjustment for past consumption has a large influence on the accumulated effect, which is \(-372\) kWh when only the ACORN group is used.
In contrast, removing the ACORN group and keeping the consumption summaries gives \(-92\) kWh, close to the main estimate.
Further sensitivity analyses are presented in Section \ref{ap-aplicacoes} of the Supplementary Material.

Regarding computation, the single selection of Mode B took 103 minutes on one processor core, which is longer than in Section \ref{sec-simulacao-tempo-real} because both the windows and the number of instants are larger.
On a laptop GPU, with the CUDA backend of \texttt{rLifting}, available on GitHub, the selection and the filtering of the whole year took about 4 minutes.
Each new half-hour, from the pointwise estimate to the bands, then took a median of 81 ms on one processor core.

Under the assumptions of Section \ref{sec-aplicacoes-dados}, these results indicate that the dynamic tariff reduced consumption by about 96 kWh per household over 2013, with further reductions when the price was high and increases when it was low.
If those assumptions do not hold, the estimates still describe how the average consumption of households on the two tariffs differed during 2013, among households with the same ACORN group and similar consumption in 2012.
The contrasts between price levels are less exposed to this limitation, although they would still be affected by differences between the two sets of households that vary along with the price events.

%%%%%%%%%%%%%%%%%%%%%%%%%%%%%%%%%%%%%%%%%%%%
\section{Final considerations}
\label{sec-consideracoes-finais}
%%%%%%%%%%%%%%%%%%%%%%%%%%%%%%%%%%%%%%%%%%%%

In this work, we estimate the \(\mathrm{FATE}\) at each time point and then smooth the resulting curve with wavelets.
The smoothing has a causal version, which uses no later observation and can therefore be applied while the data are still being collected.
The same restriction can be imposed on splines and other smoothers.
We also introduce the \(\mathrm{CFATE}\), which measures the effect accumulated since the start of treatment, and accompany both curves with simultaneous confidence bands that are updated as new observations arrive.

In the simulation studies, wavelet smoothing generally reduced the error of the pointwise estimate, by an amount that depended strongly on the type of noise.
It was also more accurate than spline smoothing in most settings where the effect had jumps or narrow peaks.
Requiring the smoothing to be causal had a cost in accuracy, although the causal version was never less accurate than the unsmoothed estimate.
In the Low Carbon London trial, the estimates suggest that the dynamic tariff reduced consumption over the year.
This reading rests on strong assumptions, however, because the households chose their own tariff.

The gain from smoothing is limited when the errors of the trajectories are correlated over time.
Such correlation does not bias the pointwise estimator, and averaging across sampling units still reduces the variance.
What averaging does not remove is the temporal dependence itself, and the noise left in the estimated curve varies slowly and is difficult to separate from the effect.
The thresholds we adopted are motivated by independent noise.
Estimating the noise level separately at each resolution level, as proposed by \cite{johnstone_wavelet_1997}, may recover part of the gain, although the coarser levels offer few coefficients for this purpose, especially within short windows.

In the causal version, the wavelet configuration must also be chosen without future data.
We fixed it in advance, from pilot samples or prior knowledge, or selected it once from an initial stretch of the series.
Updating this choice as data accumulate could help when the effect or the noise changes over time, although each new selection adds computation.

At each \(t_k\), the confidence bands are simultaneous over the whole post-treatment curve observed so far.
This guarantee applies to the band reported at one \(t_k\) fixed in advance, not jointly to all the bands reported along the way.
Stopping a study the first time the band excludes zero would therefore inflate the probability of error, and monitoring rules of this kind call for sequential testing procedures.

The centered band follows the shape of the smoothed curve, but at a price.
In the simulation studies, it was generally wider than the widened band.
Its coverage also relies on the additional condition in Equation \eqref{eq:condicao_banda_centrada}, which may be violated when the smoothing bias is large relative to the sampling variability.
The widened band needs no such condition, but it is never narrower than the unsmoothed band.
Whether a band can be narrower on average and still have guaranteed coverage remains to be investigated.
One possibility is to studentize the deviations, which could also limit how much a noisy later period widens the band over earlier instants.

Two extensions involve only the pointwise estimator and are straightforward.
The linearity assumption can be relaxed by replacing the least squares fit at each time point with a flexible regression method.
Double robustness can be added through an augmented inverse probability weighting estimator, as \cite{testa_doubly-robust_2025} have already done for functional outcomes with flexible nuisance models and cross-fitting.
We left it out only to isolate the contribution of smoothing.
In both cases, the smoothing step is unchanged, and the widened band can be built from any valid band for the new unsmoothed estimate.

The common observation grid is easy to relax in retrospective analyses, but difficult when the estimation must be operationally causal.
Occasional missing readings can be handled in both cases by fitting each time point with the units observed there, as in Section \ref{sec-aplicacoes}.
This is no longer feasible when each unit has its own observation times.
Retrospectively, interpolating each trajectory onto a common grid is enough, and wavelets can serve this purpose without any smoothing, by retaining all their coefficients.

In a causal study, however, interpolating between two observation times uses the later one, so the missing values have to be predicted from the past.
Ideally, this would be done by a method able to correctly anticipate the next value of a partially observed curve.
The dynamic updating of \cite{shang_functional_2017}, developed for functional time series, is a promising starting point, provided that the prediction error is carried into the bands.
The difficulty therefore lies in the pointwise estimator rather than in the smoothing.
In fact, \texttt{rLifting} can already smooth series observed at unequally spaced times, although we did not evaluate this case.

Finally, causal smoothing carries over to more general designs, such as those with time-varying confounders, repeated treatments or treatment decisions based on past outcomes.
What is missing in these designs is a pointwise estimator that identifies the effect, under additional assumptions such as those discussed by \cite{ying_causality_2024} and \cite{hernan_causal_2023}.

%%%%%%%%%%%%%%%%%%%%%%%%%%%%%%%%%%%%%%%%%%%%
% References
%%%%%%%%%%%%%%%%%%%%%%%%%%%%%%%%%%%%%%%%%%%%

\bibliographystyle{plainnat}
\bibliography{references}

%%%%%%%%%%%%%%%%%%%%%%%%%%%%%%%%%%%%%%%%%%%%%
% Tables
%%%%%%%%%%%%%%%%%%%%%%%%%%%%%%%%%%%%%%%%%%%%%
\clearpage
%%%%%%%%%%%%%%%%%%%%%%%%%%%%%%%%%%%%%%%%%%%%%

% Supplementary material. Input at the end of main.tex, so that cross-references resolve.
\clearpage
\setcounter{section}{0}\setcounter{table}{0}\setcounter{figure}{0}\setcounter{equation}{0}
\renewcommand{\thesection}{S\arabic{section}}
\numberwithin{table}{section}
\numberwithin{figure}{section}
\numberwithin{equation}{section}
\numberwithin{proposition}{section}
\renewcommand{\theHsection}{supp.\arabic{section}}
\renewcommand{\theHtable}{supp.\arabic{section}.\arabic{table}}
\renewcommand{\theHfigure}{supp.\arabic{section}.\arabic{figure}}
\renewcommand{\theHequation}{supp.\arabic{section}.\arabic{equation}}
\begin{center}{\Large\bfseries Supplementary Material}\end{center}

\label{ap-simulacoes-completas}

This supplement establishes the asymptotic properties of the confidence bands and reports the specification and the complete results of the simulation study, together with the sensitivity analyses of the real data illustration.

\section{Asymptotic properties of the confidence bands}\label{sec-supp-bands}

This section states and proves the properties of the confidence bands of Section \ref{sec-bootstrap-ic} as the number of sampling units \(N\) grows, with the time point \(t_k\), the level \(\alpha\) and the number of time points \(T\) held fixed (\(T\) need not be known in advance).

The sampling units \(\big(\mathbf{X}_i,A_i,Y_i(t_0),\ldots,Y_i(t_{T-1})\big)\), \(i=1,\ldots,N\), are independent and identically distributed, and the outcomes follow the model of Section \ref{sec-estimador-pontual},
\[
    Y_i(t_j)
    =
    \mathbf{X}_i^{\mathsf{T}}\boldsymbol{\zeta}^{(a)}(t_j)
    +
    \epsilon_i^{(a)}(t_j)
    +
    \eta_{ij},
    \quad \text{for } A_i=a.
\]
We assume that \(\mathbf{X}_i\), \(\epsilon_i^{(a)}(t_j)\) and \(\eta_{ij}\) have finite fourth moments, that \(\mathbb{E}\{\epsilon_i^{(a)}(t_j)+\eta_{ij}\mid\mathbf{X}_i,A_i=a\}=0\), that \(\mathbb{P}(A_i=a)>0\) and that the matrix \(\mathbf{Q}_a=\mathbb{E}(\mathbf{1}\{A_i=a\}\mathbf{X}_i\mathbf{X}_i^{\mathsf{T}})\) is invertible, for \(a\in\{0,1\}\).
The target is
\[
    \theta(t_j)
    =
    \mathbb{E}(\mathbf{X}_i)^{\mathsf{T}}
    \left(
    \boldsymbol{\zeta}^{(1)}(t_j)-\boldsymbol{\zeta}^{(0)}(t_j)
    \right),
\]
which is the \(\mathrm{FATE}\) under the identification assumptions of Section \ref{sec-inferencia-causal-funcional}.

\subsection{Unsmoothed resamples}

In each bootstrap resample, the sampling units are drawn with replacement, \(\bar{\mathbf{X}}\) and the regression coefficients are recomputed, and resamples in which either regression is not identifiable are redrawn.
For a curve \(v\) on the grid, let \(\|v\|=\max_{t_{\mathrm{treat}}\leq t_j\leq t_k}|v(t_j)|\), and let \(q_0\) and \(q\) be the \((1-\alpha)\) quantiles of \(\|\hat{\theta}^{*}-\hat{\theta}\|\) and \(\|\hat{\theta}^{*}-\tilde{\theta}\|\) over the resamples (that is, with \(B\to\infty\)).
Since \(\hat{\theta}\) is a continuously differentiable function of sample means, the bootstrap is consistent for it (see Theorems 23.4 and 23.5 of \cite{van_der_vaart_asymptotic_1998}), and, provided that the variance of its limit in Proposition \ref{prop:pontual} is positive at every time point, the band \(\hat{\theta}\pm q_0\) covers \(\theta\) with probability tending to \(1-\alpha\), by the argument of Lemma 23.3 of the same reference.
Every band that contains it has asymptotic coverage of at least \(1-\alpha\), whatever the smoothed curve \(\tilde{\theta}\).
This is the case of the widened band, by definition, and of \(\tilde{\theta}\pm(q_0+\|\hat{\theta}-\tilde{\theta}\|)\), by the triangle inequality, which also shows that the latter is at least as wide as the widened and the centered bands.

The centered band does not contain \(\hat{\theta}\pm q_0\) in general.
However, when \(q\geq q_0\), which can be checked in the data, it covers \(\theta\) whenever \(\|\tilde{\theta}-\theta\|\leq q_0\).
The inequality of \cite{anderson_integral_1955}, by which a shifted Gaussian vector is less concentrated around the origin than a centered one, indicates that \(q\) is not smaller than \(q_0\) in large samples.

The same arguments apply to the \(\mathrm{CFATE}\), since \(\hat{\Theta}\) is a fixed linear transformation of \(\hat{\theta}\), at the time points after \(t_{\mathrm{treat}}\), where it is not identically zero.

\subsection{Smoothed resamples}\label{sec-supp-smoothed}

Let \(q_s\) be the \((1-\alpha)\) quantile of \(\|\mathcal{M}(\hat{\theta}^{*})-\tilde{\theta}\|\) over the resamples, with \(\tilde{\theta}=\mathcal{M}(\hat{\theta})\).
When the thresholds are of smaller order than \(N^{-1/2}\), which amounts to undersmoothing (see \cite{hall_effect_1992}), \(\mathcal{M}(\hat{\theta}^{*})-\tilde{\theta}\) differs from \(\hat{\theta}^{*}-\hat{\theta}\) by \(o_P(N^{-1/2})\), and the smoothed-resample band \(\tilde{\theta}\pm q_s\) has asymptotic coverage \(1-\alpha\).

This need not hold when the thresholds are of the order of \(N^{-1/2}\), a difficulty also found in bootstrapping other estimators that set coefficients exactly to zero (see \cite{chatterjee_bootstrapping_2011}).
The least favorable setting for this band among the wavelet operators in the simulation studies illustrates this point, namely the causal version of \(\mathcal{M}\) with the \emph{Sigmoid} effect, white noise, \(N=1000\) and \(T=1024\).
The condition in Equation \eqref{eq:condicao_banda_centrada} requires the largest error of the smoothed curve, \(\|\tilde{\theta}-\theta\|\), to remain within the half-width \(q_0\) of the unsmoothed band with probability at least \(1-\alpha\), and, in this setting, it does so in all replications.
Accordingly, the centered band covers \(\theta\) in all of them, whereas the smoothed-resample band covers it in only 83.9\%.
With splines, the failure has another source, the smoothing bias, which this band does not account for, and it can be complete: in \emph{Step}, with white noise only, \(N=1000\) and \(T=4096\), it never covers \(\theta\) for the tuned, GCV and causal splines, whereas their centered bands cover it in 94.1\% to 99.1\% of the replications.

\section{Simulation study}\label{sec-supp-sim}

This section complements Section 4 of the main text with the specification of the data-generating process and the complete results of the simulation study.
The latter comprise the bias, coverage and width of the bands in all settings, the results for the \(\mathrm{CFATE}\), the experiment with an unobserved confounder and the details of the real-time procedure.
The code to reproduce all results is available at \url{https://github.com/mkyou/causal_inference}, and the computations were run with \texttt{R} version 4.6.1.

\subsection{Data-generating process}\label{sec-supp-dgp}

This subsection gives the details of the design of Section 4.1 that were omitted from the main text.
The covariates follow the descriptive statistics of the male cohort in the case study of \cite{ecker_causal_2024}, with three differences.
The year of first income has mean \(-2.3\) instead of 1971.7, with the same standard deviation.
The number of siblings, which they report with mean 2.3 and standard deviation 1.8, follows a Poisson distribution with mean 2.3.
The intercept of the propensity model in Equation \eqref{eq:propensao} is \(-6.194\) instead of \(-2.194\).

The coefficients of the control group in Equation \eqref{eq:simulacao-modelo} are \(\zeta^{(0)}_0(t)=2\log(t+0.5)\) for the intercept and \(\zeta^{(0)}_k(t)=b_k\bigl((t-20)/60\bigr)\) for the \(k\)-th covariate, where the functions \(b_k\) are given in Table \ref{tab:supp-zeta}.
The time argument of \(b_k\) is rescaled to the interval \([0,1]\), on which these functions were specified.

\begin{table}[htbp]
\centering
\caption{Coefficient functions \(b_k(s)\) of the control group, with \(s=(t-20)/60\in[0,1]\).}\label{tab:supp-zeta}
\begin{tabular}{cc@{\hspace{1.5cm}}cc@{\hspace{1.5cm}}cc}
\toprule
\(k\) & \(b_k(s)\) & \(k\) & \(b_k(s)\) & \(k\) & \(b_k(s)\)\\
\midrule
1 & \(-0.02\) & 4 & \(0.2\,s\) & 7 & \(-0.1\)\\
2 & \(0.5\,\mathrm{e}^{-2s}\) & 5 & \(0.01\sin(10s)\) & 8 & \(0.1\,\mathrm{e}^{-s}\)\\
3 & \(-0.1+0.2(s-0.5)^2\) & 6 & \(0.05\) & 9 & \(0.15\,\mathrm{e}^{-s}\)\\
\bottomrule
\end{tabular}
\end{table}

The treatment effect \(\delta(t)\) is zero for \(t<t_{\mathrm{treat}}\).
For \(t\geq t_{\mathrm{treat}}=50\), let \(z(t)=\min\{(t-50)/15,\,1\}\) and \(x(t)=\min\{(t-50)/30,\,1\}\).
The four scenarios are then given by
\begin{align*}
    \delta_{\textit{Sigmoid}}(t) &= 2z^3\,(10-15z+6z^2),\\
    \delta_{\textit{Bumps}}(t) &= 3\sum_{j=1}^{11}\frac{h_j}{1+\bigl|(x-p_j)/w_j\bigr|^4},\\
    \delta_{\textit{Doppler}}(t) &= 5\sqrt{x(1-x)}\,\sin\!\Bigl(\frac{6\pi}{x+0.25}\Bigr),\\
    \delta_{\textit{Step}}(t) &= 4\bigl[\mathbb{I}(x>0.2)+\mathbb{I}(x>0.4)+\mathbb{I}(x>0.6)-2\,\mathbb{I}(x>0.8)\bigr],
\end{align*}
where the positions \(p_j\), heights \(h_j\) and widths \(w_j\) of the eleven peaks of \textit{Bumps} are given in Table \ref{tab:supp-bumps}.

\begin{table}[htbp]
\centering
\caption{Positions, heights and widths of the peaks of the \textit{Bumps} effect.}\label{tab:supp-bumps}
\footnotesize
\begin{tabular}{crrrrrrrrrrr}
\toprule
\(j\) & 1 & 2 & 3 & 4 & 5 & 6 & 7 & 8 & 9 & 10 & 11\\
\midrule
\(p_j\) & 0.10 & 0.13 & 0.15 & 0.23 & 0.25 & 0.40 & 0.44 & 0.65 & 0.76 & 0.78 & 0.81\\
\(h_j\) & 4 & \(-5\) & 3 & \(-4\) & 5 & \(-4.2\) & 2.1 & 4.3 & \(-3.1\) & 5.1 & \(-4.2\)\\
\(w_j\) & 0.005 & 0.005 & 0.006 & 0.010 & 0.010 & 0.030 & 0.010 & 0.010 & 0.005 & 0.008 & 0.005\\
\bottomrule
\end{tabular}
\end{table}

\subsection{Complete results}\label{sec-supp-resultados}

\paragraph{Candidates and hyperparameter selection.}
Table \ref{tab:supp-candidates} lists the candidates of each method in the selection on the pilot samples described in Section 4.2.
Candidates that proved clearly inferior to the others in the pilots were not evaluated for the larger values of \(T\), to reduce the computation.
For the causal wavelet, these were the family \texttt{db2} for \(T=1024\) and \(T=4096\), and, for \(T=4096\), also the family \texttt{cdf97}, the SURE rule and the window length 64.
For the \(\mathrm{CFATE}\), the family, thresholding rule, shrinkage, constant \(\beta\) and shifts of the wavelets are selected on the integrated curve, whereas the window length and the number of windows of the causal wavelet are those selected for the \(\mathrm{FATE}\).
The splines and the EWMA are selected on the integrated curve among the same candidates.

\begin{table}[htbp]
\centering
\caption{Candidates of each method in the selection on the pilot samples. The constant \(\beta\) scales the universal threshold.}\label{tab:supp-candidates}
\footnotesize
\begin{tabular}{lp{11.2cm}}
\toprule
Method & Candidates\\
\midrule
Offline wavelet & Families \texttt{haar}, \texttt{db2}, \texttt{cdf53}, \texttt{cdf97} and \texttt{dd4}. Universal rule with \(\beta\in\{0,\,0.15,\,0.3,\,0.5,\,0.75,\,1,\,1.5,\,2,\,3.5\}\), or SURE. Hard, soft, semisoft and SCAD shrinkage. One reconstruction, or the average of eight shifted reconstructions.\\
Causal wavelet & The same families, rules, shrinkages and values of \(\beta\), with window length \(W\in\{32,64,128\}\) for \(T=256\) and \(W\in\{32,64,128,256\}\) for \(T=1024\) and \(T=4096\), and one or four windows averaged.\\
Tuned spline & \(\lambda=10^{-4+0.25m}\), for \(m=0,\dots,52\) (53 values, from \(10^{-4}\) to \(10^{9}\)).\\
Causal spline & \(\lambda=10^{-4+0.25m}\), for \(m=0,\dots,60\) (61 values, from \(10^{-4}\) to \(10^{11}\)).\\
EWMA & The weight \(w=1\) (no smoothing) and 24 values equally spaced on the logarithmic scale between 0.001 and 0.9.\\
GCV spline and smooth-then-estimate & The same 53 values of \(\lambda\) as the tuned spline, chosen by GCV on each curve.\\
\bottomrule
\end{tabular}
\end{table}

\paragraph{Estimation of the FATE.}
Tables \ref{tab:supp-fate} and \ref{tab:supp-fate-width} report, for each effect and noise setting, the NRMSE, bias, coverage and average width of the bands of all methods over the 1000 replications.
The width of the centered band is at least that of the unsmoothed band in practically all settings.
The widened band has practically the same width as the unsmoothed one (ratio of at most 1.002), except for the GCV spline and smooth-then-estimate, for which the ratio reaches 1.07 and 2.15.

{\renewcommand{\baselinestretch}{1}\scriptsize\setlength{\tabcolsep}{3pt}\renewcommand{\arraystretch}{0.86}
\begin{longtable}{llccccc}
\caption{Estimation of the \(\mathrm{FATE}\) over 1000 replications, all settings. Each cell reports \(T=256/1024/4096\). NRMSE: root mean squared error after treatment divided by the range of the true curve. Bias: mean error after treatment. Coverage: percentage of replications in which the simultaneous 95\% band contains the whole curve. The unsmoothed estimate has a single band, shown in the widened column. FFSCB: analytical band of \cite{lieblFastFairSimultaneous2023} computed from the individually smoothed curves, for the tuned spline and smooth-then-estimate only.}\label{tab:supp-fate}\\
\toprule
 & & & & \multicolumn{3}{c}{Coverage (\%)}\\
\cmidrule(lr){5-7}
 & Method & NRMSE (\%) & Bias & Centered & Widened & FFSCB\\
\midrule
\endfirsthead
\caption[]{(continued)}\\
\toprule
 & & & & \multicolumn{3}{c}{Coverage (\%)}\\
\cmidrule(lr){5-7}
 & Method & NRMSE (\%) & Bias & Centered & Widened & FFSCB\\
\midrule
\endhead
\bottomrule
\endfoot
\multicolumn{7}{l}{\textbf{\(N=1000\)}}\\*
\addlinespace[2pt]
\multicolumn{7}{l}{\textit{White and correlated noise}}\\*
\multirow{8}{*}{\rotatebox[origin=c]{90}{Sigmoid}} & Unsmoothed & 3.42/3.40/3.39 & 0.000/0.000/0.000 & -- & 94.5/95.7/95.5 & --\\*
 & Offline wavelet & 2.22/2.18/2.12 & $-$0.001/0.006/0.008 & 100/100/100 & 94.5/95.7/95.5 & --\\*
 & Tuned spline & 2.19/2.11/2.09 & 0.002/0.002/0.002 & 100/100/100 & 94.5/95.7/95.5 & 95.1/95.2/95.1\\*
 & GCV spline & 2.30/2.30/2.29 & 0.000/0.000/0.000 & 100/100/100 & 94.5/95.7/95.5 & --\\*
 & Smooth-then-estimate & 2.28/2.30/2.29 & 0.001/0.000/0.000 & 100/100/100 & 94.5/95.7/95.5 & 95.5/95.7/96.2\\*
 & Causal wavelet & 2.81/2.57/2.43 & $-$0.028/$-$0.009/$-$0.009 & 99.8/100/100 & 94.5/95.7/95.5 & --\\
\end{longtable}}

{\renewcommand{\baselinestretch}{1}\scriptsize\setlength{\tabcolsep}{3pt}\renewcommand{\arraystretch}{0.86}
\begin{longtable}{llccc}
\caption{Average width of the simultaneous 95\% bands for the \(\mathrm{FATE}\), in the settings of Table~\ref{tab:supp-fate}. The width of each replication is the mean, over the post-treatment instants, of the difference between the upper and lower limits of the band. Each cell reports \(T=256/1024/4096\). The unsmoothed estimate has a single band, shown in the widened column.}\label{tab:supp-fate-width}\\
\toprule
 & Method & Centered & Widened & FFSCB\\
\midrule
\endfirsthead
\caption[]{(continued)}\\
\toprule
 & Method & Centered & Widened & FFSCB\\
\midrule
\endhead
\bottomrule
\endfoot
\multicolumn{5}{l}{\textbf{\(N=1000\)}}\\*
\addlinespace[2pt]
\multicolumn{5}{l}{\textit{White and correlated noise}}\\*
\multirow{8}{*}{\rotatebox[origin=c]{90}{Sigmoid}} & Unsmoothed & -- & 1.07/1.18/1.27 & --\\*
 & Offline wavelet & 1.36/1.50/1.65 & 1.07/1.18/1.27 & --\\*
 & Tuned spline & 1.34/1.48/1.61 & 1.07/1.18/1.27 & 0.58/0.57/0.56\\*
 & GCV spline & 1.30/1.44/1.57 & 1.07/1.18/1.27 & --\\*
 & Smooth-then-estimate & 1.31/1.45/1.57 & 1.07/1.18/1.27 & 0.64/0.67/0.69\\*
 & Causal wavelet & 1.27/1.46/1.58 & 1.07/1.18/1.27 & --\\
\end{longtable}}

\paragraph{Estimation of the CFATE.}
Tables \ref{tab:supp-cfate} and \ref{tab:supp-cfate-width} report the same measures for the \(\mathrm{CFATE}\), which is obtained by integrating the smoothed or the unsmoothed estimate as described in Section 4.1.
The NRMSE of each smoothed estimate is between 0.965 and 1.005 times that of the unsmoothed one, except for smooth-then-estimate, whose ratio exceeds 1.005 in 33 of the 72 settings and reaches 8.2.
The widened band has the same width as the unsmoothed band for all methods except smooth-then-estimate, whose ratio reaches 1.53.

{\renewcommand{\baselinestretch}{1}\scriptsize\setlength{\tabcolsep}{3pt}\renewcommand{\arraystretch}{0.86}
\begin{longtable}{llcccc}
\caption{Estimation of the \(\mathrm{CFATE}\) over 1000 replications, all settings. Each cell reports \(T=256/1024/4096\). NRMSE: root mean squared error after treatment divided by the range of the true \(\mathrm{CFATE}\) after treatment. Bias and coverage as in Table~\ref{tab:supp-fate}. The unsmoothed estimate has a single band, shown in the widened column.}\label{tab:supp-cfate}\\
\toprule
 & & & & \multicolumn{2}{c}{Coverage (\%)}\\
\cmidrule(lr){5-6}
 & Method & NRMSE (\%) & Bias & Centered & Widened\\
\midrule
\endfirsthead
\caption[]{(continued)}\\
\toprule
 & & & & \multicolumn{2}{c}{Coverage (\%)}\\
\cmidrule(lr){5-6}
 & Method & NRMSE (\%) & Bias & Centered & Widened\\
\midrule
\endhead
\bottomrule
\endfoot
\multicolumn{6}{l}{\textbf{\(N=1000\)}}\\*
\addlinespace[2pt]
\multicolumn{6}{l}{\textit{White and correlated noise}}\\*
\multirow{8}{*}{\rotatebox[origin=c]{90}{Sigmoid}} & Unsmoothed & 0.97/0.93/0.95 & 0.018/0.006/$-$0.014 & -- & 94.0/96.3/95.4\\*
 & Offline wavelet & 0.97/0.93/0.95 & 0.024/0.007/$-$0.014 & 94.2/96.2/95.4 & 94.0/96.3/95.4\\*
 & Tuned spline & 0.97/0.93/0.95 & 0.020/0.008/$-$0.012 & 94.0/96.4/95.4 & 94.0/96.3/95.4\\*
 & GCV spline & 0.97/0.93/0.95 & 0.018/0.006/$-$0.014 & 94.0/96.3/95.4 & 94.0/96.3/95.4\\*
 & Smooth-then-estimate & 0.97/0.93/0.95 & 0.053/0.008/$-$0.014 & 93.9/96.3/95.5 & 94.0/96.3/95.4\\*
 & Causal wavelet & 0.97/0.93/0.95 & 0.000/0.006/$-$0.013 & 93.9/96.3/95.4 & 94.0/96.3/95.4\\
\end{longtable}}

{\renewcommand{\baselinestretch}{1}\scriptsize\setlength{\tabcolsep}{3pt}\renewcommand{\arraystretch}{0.86}
\begin{longtable}{llcccc}
\caption{Average width of the simultaneous 95\% bands for the \(\mathrm{CFATE}\), in the settings of Table~\ref{tab:supp-cfate}, computed as in Table~\ref{tab:supp-fate-width}. Each cell reports \(T=256/1024/4096\).}\label{tab:supp-cfate-width}\\
\toprule
 & & \multicolumn{2}{c}{\(N=1000\)} & \multicolumn{2}{c}{\(N=4000\)}\\
\cmidrule(lr){3-4}\cmidrule(lr){5-6}
 & Method & Centered & Widened & Centered & Widened\\
\midrule
\endfirsthead
\caption[]{(continued)}\\
\toprule
 & & \multicolumn{2}{c}{\(N=1000\)} & \multicolumn{2}{c}{\(N=4000\)}\\
\cmidrule(lr){3-4}\cmidrule(lr){5-6}
 & Method & Centered & Widened & Centered & Widened\\
\midrule
\endhead
\bottomrule
\endfoot
\multicolumn{6}{l}{\textit{White and correlated noise}}\\*
\multirow{8}{*}{\rotatebox[origin=c]{90}{Sigmoid}} & Unsmoothed & -- & 6.89/6.85/6.84 & -- & 3.42/3.40/3.39\\*
 & Offline wavelet & 6.91/6.85/6.84 & 6.89/6.85/6.84 & 3.43/3.41/3.40 & 3.42/3.40/3.39\\*
 & Tuned spline & 6.92/6.87/6.85 & 6.89/6.85/6.84 & 3.43/3.41/3.40 & 3.42/3.40/3.39\\*
 & GCV spline & 6.89/6.85/6.84 & 6.89/6.85/6.84 & 3.42/3.40/3.39 & 3.42/3.40/3.39\\*
 & Smooth-then-estimate & 6.91/6.85/6.84 & 6.89/6.85/6.84 & 3.43/3.41/3.40 & 3.42/3.40/3.39\\*
 & Causal wavelet & 6.89/6.85/6.84 & 6.89/6.85/6.84 & 3.42/3.40/3.39 & 3.42/3.40/3.39\\*
 & Causal spline & 6.89/6.85/6.84 & 6.89/6.85/6.84 & 3.42/3.40/3.39 & 3.42/3.40/3.39\\
\end{longtable}}

\paragraph{Unobserved confounding.}
Table \ref{tab:supp-confounding} reports the experiment of Section 4.3 in which the covariate \(X_6\) is omitted from the estimator, although it is used to generate the data.
Each cell shows the result with all covariates observed followed by the result with \(X_6\) omitted, for the same data.

{\renewcommand{\baselinestretch}{1}\scriptsize\setlength{\tabcolsep}{3pt}\renewcommand{\arraystretch}{0.86}
\begin{longtable}{llccccc}
\caption{Estimation of the \(\mathrm{FATE}\) with all covariates observed \(\to\) with \(X_6\) omitted from the estimator. Same data in both cases, 200 replications, \(T=1024\), white and correlated noise. Columns as in Table~\ref{tab:supp-fate}.}\label{tab:supp-confounding}\\
\toprule
 & & & & \multicolumn{3}{c}{Coverage (\%)}\\
\cmidrule(lr){5-7}
 & Method & NRMSE (\%) & Bias & Centered & Widened & FFSCB\\
\midrule
\endfirsthead
\caption[]{(continued)}\\
\toprule
 & & & & \multicolumn{3}{c}{Coverage (\%)}\\
\cmidrule(lr){5-7}
 & Method & NRMSE (\%) & Bias & Centered & Widened & FFSCB\\
\midrule
\endhead
\bottomrule
\endfoot
\multicolumn{7}{l}{\textbf{\(N=1000\)}}\\*
\addlinespace[2pt]
\multirow{5}{*}{\rotatebox[origin=c]{90}{Sigmoid}} & Unsmoothed & 3.41$\,\to\,$3.51 & $-$0.001$\,\to\,$0.048 & -- & 96.5$\,\to\,$92.5 & --\\*
 & Offline wavelet & 2.16$\,\to\,$2.38 & 0.005$\,\to\,$0.054 & 100$\,\to\,$100 & 96.5$\,\to\,$92.5 & --\\*
 & Causal wavelet & 2.59$\,\to\,$2.71 & $-$0.010$\,\to\,$0.039 & 100$\,\to\,$100 & 96.5$\,\to\,$92.5 & --\\*
 & Tuned spline & 2.10$\,\to\,$2.29 & 0.001$\,\to\,$0.050 & 100$\,\to\,$100 & 96.5$\,\to\,$92.5 & 97.0$\,\to\,$91.0\\*
 & GCV spline & 2.29$\,\to\,$2.47 & $-$0.001$\,\to\,$0.048 & 100$\,\to\,$100 & 96.5$\,\to\,$92.5 & --\\
\cmidrule(lr){2-7}
\multirow{5}{*}{\rotatebox[origin=c]{90}{Bumps}} & Unsmoothed & 1.51$\,\to\,$1.48 & $-$0.005$\,\to\,$0.002 & -- & 96.5$\,\to\,$97.0 & --\\*
 & Offline wavelet & 1.18$\,\to\,$1.15 & $-$0.006$\,\to\,$0.002 & 100$\,\to\,$100 & 96.5$\,\to\,$97.0 & --\\
\end{longtable}}

\paragraph{Real-time procedure.}
Tables \ref{tab:supp-rt-after} and \ref{tab:supp-rt-post} complement Table 3 of the main text.
They report the comparison between the two modes of the causal wavelet of Section 4.4 for the \(\mathrm{FATE}\) and the \(\mathrm{CFATE}\), including the relative difference between the modes, the coverage of the centered and widened bands and the ratio between their widths.

\begin{table}[htbp]
\centering
{\renewcommand{\baselinestretch}{1}\footnotesize\setlength{\tabcolsep}{3.5pt}\renewcommand{\arraystretch}{0.95}
\caption{Real-time simulation over 200 replications with \(N=1000\), \(T=1024\) and both noise components. A and B denote the modes of the causal wavelet, and Unsm. the unsmoothed estimate. Diff. is the difference between the NRMSE of mode B and that of mode A relative to the latter, with its standard error in parentheses. Worse is the number of replications, out of 200, in which mode B has a larger error than the unsmoothed estimate. Width ratio is the ratio between the average widths of the centered bands of modes B and A. The widened band has the same width in both modes. Errors, coverage and widths are computed after \(t_s\).}\label{tab:supp-rt-after}
\begin{tabular}{llccccccccc}
\toprule
& & & \multicolumn{3}{c}{NRMSE (\%)} & \multicolumn{2}{c}{B vs.\ A} & \multicolumn{2}{c}{Coverage (\%), A/B} & Width ratio\\
\cmidrule(lr){4-6}\cmidrule(lr){7-8}\cmidrule(lr){9-10}
Target & \(t_s\) & Effect & Unsm. & A & B & Diff. (\%) & Worse & Centered & Widened & Centered\\
\midrule
\multirow{8}{*}{\(\mathrm{FATE}\)} & \multirow{4}{*}{\(25\%\)} & Sigmoid & 3.39 & 2.51 & 2.60 & 3.7 (0.5) & 0 & 100/100 & 95.0/95.0 & 0.976\\
 &  & Bumps & 1.51 & 1.29 & 1.34 & 3.5 (0.3) & 6 & 99.5/98.5 & 95.0/95.0 & 1.004\\
 &  & Doppler & 2.69 & 2.42 & 2.64 & 9.2 (1.3) & 35 & 100/100 & 95.0/95.0 & 1.040\\
 &  & Step & 3.15 & 2.10 & 2.26 & 7.7 (0.8) & 1 & 100/99.0 & 95.0/95.0 & 1.070\\
\cmidrule(lr){2-11}
 & \multirow{4}{*}{\(50\%\)} & Sigmoid & 3.39 & 2.47 & 2.51 & 1.3 (0.2) & 0 & 100/100 & 95.0/95.0 & 0.983\\
 &  & Bumps & 1.50 & 1.22 & 1.29 & 5.4 (0.5) & 0 & 99.5/99.5 & 95.0/95.0 & 0.953\\
 &  & Doppler & 2.69 & 2.37 & 2.40 & 1.3 (0.3) & 1 & 100/100 & 95.0/95.0 & 0.999\\
 &  & Step & 3.15 & 2.08 & 2.13 & 2.5 (0.5) & 1 & 100/100 & 95.0/95.0 & 0.999\\
\midrule
\multirow{8}{*}{\(\mathrm{CFATE}\)} & \multirow{4}{*}{\(25\%\)} & Sigmoid & 1.01 & 1.01 & 1.03 & 2.1 (0.9) & 109 & 96.5/97.0 & 96.5/96.5 & 1.008\\
 &  & Bumps & 13.86 & 13.69 & 13.68 & $-$0.0 (0.0) & 44 & 97.0/97.0 & 96.5/96.5 & 1.000\\
 &  & Doppler & 13.27 & 13.28 & 14.86 & 11.9 (1.0) & 150 & 96.5/97.0 & 96.5/96.5 & 1.117\\
 &  & Step & 1.51 & 1.51 & 1.75 & 15.3 (3.2) & 121 & 96.5/97.0 & 96.5/96.5 & 1.108\\
\cmidrule(lr){2-11}
 & \multirow{4}{*}{\(50\%\)} & Sigmoid & 1.11 & 1.11 & 1.11 & 0.1 (0.1) & 106 & 96.5/96.5 & 96.5/96.5 & 1.001\\
 &  & Bumps & 15.15 & 14.99 & 15.00 & 0.0 (0.0) & 58 & 97.0/97.0 & 96.5/96.5 & 1.000\\
 &  & Doppler & 14.51 & 14.54 & 14.64 & 0.7 (0.2) & 114 & 96.5/96.5 & 96.5/96.5 & 1.006\\
 &  & Step & 1.65 & 1.66 & 1.66 & 0.1 (0.1) & 101 & 96.5/96.5 & 96.5/96.5 & 1.002\\
\bottomrule
\end{tabular}}
\end{table}

\begin{table}[htbp]
\centering
{\renewcommand{\baselinestretch}{1}\footnotesize\setlength{\tabcolsep}{3.5pt}\renewcommand{\arraystretch}{0.95}
\caption{Real-time simulation over 200 replications with \(N=1000\), \(T=1024\) and both noise components. A and B denote the modes of the causal wavelet, and Unsm. the unsmoothed estimate. Diff. is the difference between the NRMSE of mode B and that of mode A relative to the latter, with its standard error in parentheses. Worse is the number of replications, out of 200, in which mode B has a larger error than the unsmoothed estimate. Width ratio is the ratio between the average widths of the centered bands of modes B and A. The widened band has the same width in both modes. Errors, coverage and widths are computed over the whole post-treatment period, in which mode B is unsmoothed until \(t_s\).}\label{tab:supp-rt-post}
\begin{tabular}{llccccccccc}
\toprule
& & & \multicolumn{3}{c}{NRMSE (\%)} & \multicolumn{2}{c}{B vs.\ A} & \multicolumn{2}{c}{Coverage (\%), A/B} & Width ratio\\
\cmidrule(lr){4-6}\cmidrule(lr){7-8}\cmidrule(lr){9-10}
Target & \(t_s\) & Effect & Unsm. & A & B & Diff. (\%) & Worse & Centered & Widened & Centered\\
\midrule
\multirow{8}{*}{\(\mathrm{FATE}\)} & \multirow{4}{*}{\(25\%\)} & Sigmoid & 3.41 & 2.59 & 2.85 & 10.0 (0.6) & 0 & 100/100 & 96.5/96.5 & 0.954\\
 &  & Bumps & 1.51 & 1.31 & 1.39 & 6.4 (0.3) & 6 & 99.5/98.5 & 96.5/96.5 & 0.995\\
 &  & Doppler & 2.70 & 2.48 & 2.67 & 7.8 (1.0) & 35 & 100/100 & 96.5/96.5 & 1.026\\
 &  & Step & 3.17 & 2.10 & 2.55 & 21.0 (0.7) & 1 & 100/99.0 & 96.5/96.5 & 1.041\\
\cmidrule(lr){2-11}
 & \multirow{4}{*}{\(50\%\)} & Sigmoid & 3.41 & 2.59 & 3.02 & 16.5 (0.5) & 0 & 100/100 & 96.5/96.5 & 0.934\\
 &  & Bumps & 1.51 & 1.31 & 1.41 & 8.0 (0.4) & 0 & 99.5/99.5 & 96.5/96.5 & 0.928\\
 &  & Doppler & 2.70 & 2.48 & 2.57 & 3.5 (0.2) & 1 & 100/99.5 & 96.5/96.5 & 0.968\\
 &  & Step & 3.17 & 2.10 & 2.73 & 29.5 (0.6) & 1 & 100/100 & 96.5/96.5 & 0.947\\
\midrule
\multirow{8}{*}{\(\mathrm{CFATE}\)} & \multirow{4}{*}{\(25\%\)} & Sigmoid & 0.90 & 0.90 & 0.92 & 2.0 (0.8) & 109 & 96.5/97.0 & 96.5/96.5 & 1.008\\
 &  & Bumps & 12.33 & 12.17 & 12.19 & 0.2 (0.0) & 44 & 97.0/97.0 & 96.5/96.5 & 1.000\\
 &  & Doppler & 11.81 & 11.81 & 13.15 & 11.3 (0.9) & 150 & 96.5/97.0 & 96.5/96.5 & 1.117\\
 &  & Step & 1.35 & 1.35 & 1.54 & 14.7 (3.0) & 121 & 96.5/97.0 & 96.5/96.5 & 1.108\\
\cmidrule(lr){2-11}
 & \multirow{4}{*}{\(50\%\)} & Sigmoid & 0.90 & 0.90 & 0.90 & 0.1 (0.1) & 106 & 96.5/96.5 & 96.5/96.5 & 1.001\\
 &  & Bumps & 12.33 & 12.17 & 12.22 & 0.5 (0.1) & 58 & 97.0/97.0 & 96.5/96.5 & 1.000\\
 &  & Doppler & 11.81 & 11.81 & 11.88 & 0.5 (0.1) & 114 & 96.5/96.5 & 96.5/96.5 & 1.006\\
 &  & Step & 1.35 & 1.35 & 1.35 & 0.1 (0.1) & 101 & 96.5/96.5 & 96.5/96.5 & 1.002\\
\bottomrule
\end{tabular}}
\end{table}

Tables \ref{tab:supp-rt-time} and \ref{tab:supp-rt-select} report the times of the real-time estimator.
They were measured on a computer with an Intel Core i5-13420H processor with 12 logical processors, using \texttt{R} version 4.6.1 and \texttt{rLifting} version 1.0.0, in 20 replications of the main run.
The selection of the configuration of mode B was timed on a single core.

\begin{table}[htbp]
\centering
{\renewcommand{\baselinestretch}{1}\footnotesize\setlength{\tabcolsep}{4pt}
\caption{Time per step of the real-time estimator, in milliseconds, measured instant by instant after the treatment. Pointwise, smoothing and interval are the medians of the three stages, where smoothing filters both the FATE and the CFATE. Smoothing (costliest) is the median time to filter the FATE alone with the costliest configuration of the grid. Total is the sum of the three stages of the main configuration, with its median, 99th percentile and maximum.}\label{tab:supp-rt-time}
\begin{tabular}{rrccccccc}
\toprule
& & \multicolumn{4}{c}{Median} & \multicolumn{3}{c}{Total}\\
\cmidrule(lr){3-6}\cmidrule(lr){7-9}
\(T\) & \(N\) & Pointwise & Smoothing & Smoothing (costliest) & Interval & Median & 99th pct. & Max\\
\midrule
256 & 1000 & 0.0025 & 0.028 & 0.021 & 0.468 & 0.500 & 0.888 & 1.90\\
256 & 4000 & 0.0074 & 0.045 & 0.038 & 2.020 & 2.072 & 2.721 & 3.07\\
1024 & 1000 & 0.0025 & 0.036 & 0.029 & 0.470 & 0.505 & 0.899 & 22.85\\
1024 & 4000 & 0.0077 & 0.057 & 0.046 & 2.030 & 2.095 & 4.331 & 7.34\\
4096 & 1000 & 0.0026 & 0.039 & 0.028 & 0.472 & 0.514 & 0.794 & 23.70\\
4096 & 4000 & 0.0076 & 0.056 & 0.046 & 2.020 & 2.084 & 2.860 & 25.40\\
\bottomrule
\end{tabular}}
\end{table}

\begin{table}[htbp]
\centering
{\renewcommand{\baselinestretch}{1}\footnotesize\setlength{\tabcolsep}{5pt}
\caption{Time, in seconds, of the single selection of the configuration of mode B, for the \(\mathrm{FATE}\) and the \(\mathrm{CFATE}\) together, with the data observed up to \(t_s\). Median and maximum over the replications timed.}\label{tab:supp-rt-select}
\begin{tabular}{rcccc}
\toprule
& \multicolumn{2}{c}{\(t_s\) at \(25\%\)} & \multicolumn{2}{c}{\(t_s\) at \(50\%\)}\\
\cmidrule(lr){2-3}\cmidrule(lr){4-5}
\(T\) & Median & Max & Median & Max\\
\midrule
256 & 5.1 & 5.1 & 9.8 & 9.8\\
1024 & 22.3 & 24.1 & 39.3 & 47.4\\
4096 & 35.3 & 35.8 & 56.6 & 70.3\\
\bottomrule
\end{tabular}}
\end{table}

\clearpage
\section{Sensitivity analyses of the real data illustration}\label{ap-aplicacoes}

This section examines how the results of Section \ref{sec-aplicacoes-resultados} depend on the assumptions and covariates used to adjust the comparison between the two tariffs.
It also reports the price events and the confidence bands for each estimand and each version of the curve.

Table \ref{tab:lcl-sensitivity} compares the annual \(\mathrm{CFATE}\) of the main model of Section \ref{sec-aplicacoes-dados} with that of four alternative specifications, all of which use the same estimator and the same resamples of households.
The first keeps only the ACORN indicators and the second only the six summaries of past consumption.
The third is the main model without the \emph{ACORN-U} households, and the fourth replaces the six summaries by a single one, computed over all half-hours from July to December 2012.

\begin{table}[!htb]
    \centering
    \footnotesize
    \setlength{\tabcolsep}{4pt}
    \caption{Estimated annual \(\mathrm{CFATE}\) of the dToU tariff at the end of 2013, in kWh per household, under each specification, with the limits of the \(95\%\) simultaneous confidence band in brackets, computed from \(B=500\) resamples of \(N=5,095\) households (\(N=5,051\) without \emph{ACORN-U}).
    Without the ACORN indicators, the effects within ACORN groups are not estimated.
    The last row accumulates the effect of the main model from \(t_s\) onwards.}
    \label{tab:lcl-sensitivity}
    \begin{tabular}{@{}lcccccc@{}}
        \toprule
        Specification & \(\mathrm{FATE}\) & \(\mathrm{FATT}\) & \(\mathrm{FATC}\) & \emph{Affluent} & \emph{Comfortable} & \emph{Adversity} \\
        \midrule
Main model & \(-96\) & \(-87\) & \(-98\) & \(-163\) & \(-34\) & \(-70\) \\*
 & {\scriptsize\([-149,-42]\)} & {\scriptsize\([-131,-43]\)} & {\scriptsize\([-156,-40]\)} & {\scriptsize\([-255,-70]\)} & {\scriptsize\([-117,49]\)} & {\scriptsize\([-137,-3]\)} \\[2pt]
ACORN only & \(-372\) & \(-389\) & \(-368\) & \(-487\) & \(-427\) & \(-203\) \\*
 & {\scriptsize\([-528,-216]\)} & {\scriptsize\([-557,-221]\)} & {\scriptsize\([-520,-215]\)} & {\scriptsize\([-820,-153]\)} & {\scriptsize\([-675,-179]\)} & {\scriptsize\([-427,20]\)} \\[2pt]
Past consumption only & \(-92\) & \(-79\) & \(-96\) & -- & -- & -- \\*
 & {\scriptsize\([-146,-39]\)} & {\scriptsize\([-123,-34]\)} & {\scriptsize\([-153,-39]\)} &  &  &  \\[2pt]
Without \emph{ACORN-U} & \(-96\) & \(-87\) & \(-98\) & \(-163\) & \(-34\) & \(-70\) \\*
 & {\scriptsize\([-151,-42]\)} & {\scriptsize\([-131,-43]\)} & {\scriptsize\([-157,-39]\)} & {\scriptsize\([-256,-70]\)} & {\scriptsize\([-117,49]\)} & {\scriptsize\([-136,-3]\)} \\[2pt]
Single summary & \(-94\) & \(-98\) & \(-93\) & \(-170\) & \(-23\) & \(-67\) \\*
 & {\scriptsize\([-143,-45]\)} & {\scriptsize\([-141,-55]\)} & {\scriptsize\([-144,-43]\)} & {\scriptsize\([-261,-78]\)} & {\scriptsize\([-101,56]\)} & {\scriptsize\([-130,-4]\)} \\
\midrule
Main model, after \(t_s\) & \(-77\) & \(-76\) & \(-78\) & \(-120\) & \(-40\) & \(-69\) \\*
 & {\scriptsize\([-117,-38]\)} & {\scriptsize\([-110,-42]\)} & {\scriptsize\([-121,-34]\)} & {\scriptsize\([-191,-49]\)} & {\scriptsize\([-103,23]\)} & {\scriptsize\([-115,-22]\)} \\
        \bottomrule
    \end{tabular}
\end{table}

Removing the \emph{ACORN-U} households, replacing the six summaries by a single one or removing the ACORN indicators changes the annual \(\mathrm{FATE}\) only slightly, with values between \(-92\) and \(-96\) kWh per household.
In contrast, the estimate reaches \(-372\) kWh when past consumption is ignored.
The households that later adopted the dynamic tariff already consumed less in 2012, so that a model without past consumption counts this previous difference as part of the effect.
This adjustment also affects the comparison among groups, since the reduction for \emph{Comfortable} households, the smallest in the main model (\(-34\) kWh), approaches that of \emph{Affluent} households when only the ACORN group is used (\(-427\) and \(-487\) kWh).
When the effect is accumulated from \(t_s\) onwards, as in the comparison among the versions of the curve, only the band of \emph{Comfortable} households includes zero.

A difference-in-differences comparison offers a check under a different assumption.
Instead of requiring past consumption and the ACORN group to account for the choice of tariff, it assumes that, without the dynamic tariff, the difference between the two sets of households would have been the same in 2013 as in 2012 (parallel trends).
Between July and December, the difference weighted by ACORN group changes from \(-0.016\) kWh per half hour in 2012 to \(-0.020\) kWh in 2013, which yields an effect of \(-0.0037\) kWh (95\% CI: \([-0.0069,-0.0005]\)).
The average of \(\hat{\theta}\) under the main model over the same months of 2013 is \(-0.0069\) kWh, at the lower limit of this interval.
Both analyses thus indicate a reduction in consumption, although it is only about half as large under parallel trends.

Table \ref{tab:lcl-price} details, for each estimand, the contrasts between the half-hours with high or low price and those at the default price.
Over the whole year and after \(t_s\), every unsmoothed contrast exceeds the half-width of its simultaneous band, and the contrasts of the three smoothed curves have the same signs with smaller magnitudes.
Since the curve of Mode B is the unsmoothed one until \(t_s\), the three versions are more directly comparable in the period after that instant.
Matching also on the type of day, weekday or weekend, changes the unsmoothed contrasts by at most 0.0011 kWh per half hour.

\begin{table}[!htb]
    \centering
    \footnotesize
    \setlength{\tabcolsep}{2.5pt}
    \caption{Difference in the estimated effect between the half-hours with high or low price and those at the default price of the same month and time of day, in kWh per half hour, over 2013 and after \(t_s\), for \(N=5,095\) households.
    The columns correspond to the unsmoothed estimate (U), the non-causal wavelet (NC) and the causal wavelet in Mode A (A) and in Mode B (B), and \(h\) is the half-width of the \(95\%\) simultaneous band of the two unsmoothed contrasts of each estimand.}
    \label{tab:lcl-price}
    \begin{tabular}{@{}lcccccccccc@{}}
        \toprule
         & \multicolumn{5}{c}{Whole year} & \multicolumn{5}{c}{After \(t_s\)} \\
        \cmidrule(lr){2-6}\cmidrule(l){7-11}
        Estimand & U & \(h\) & NC & A & B & U & \(h\) & NC & A & B \\
        \midrule
\multicolumn{11}{l}{\emph{High price}} \\
\(\mathrm{FATE}\) & \(-0.0131\) & \(0.0019\) & \(-0.0104\) & \(-0.0081\) & \(-0.0113\) & \(-0.0098\) & \(0.0018\) & \(-0.0074\) & \(-0.0066\) & \(-0.0072\) \\
\(\mathrm{FATT}\) & \(-0.0132\) & \(0.0019\) & \(-0.0115\) & \(-0.0089\) & \(-0.0117\) & \(-0.0097\) & \(0.0017\) & \(-0.0081\) & \(-0.0071\) & \(-0.0075\) \\
\(\mathrm{FATC}\) & \(-0.0130\) & \(0.0020\) & \(-0.0104\) & \(-0.0078\) & \(-0.0112\) & \(-0.0098\) & \(0.0018\) & \(-0.0074\) & \(-0.0065\) & \(-0.0071\) \\
\emph{Affluent} & \(-0.0154\) & \(0.0030\) & \(-0.0109\) & \(-0.0086\) & \(-0.0115\) & \(-0.0126\) & \(0.0029\) & \(-0.0086\) & \(-0.0081\) & \(-0.0069\) \\
\emph{Comfortable} & \(-0.0143\) & \(0.0035\) & \(-0.0090\) & \(-0.0070\) & \(-0.0110\) & \(-0.0101\) & \(0.0033\) & \(-0.0058\) & \(-0.0049\) & \(-0.0052\) \\
\emph{Adversity} & \(-0.0093\) & \(0.0030\) & \(-0.0051\) & \(-0.0029\) & \(-0.0069\) & \(-0.0062\) & \(0.0030\) & \(-0.0029\) & \(-0.0025\) & \(-0.0026\) \\
\midrule
\multicolumn{11}{l}{\emph{Low price}} \\
\(\mathrm{FATE}\) & \(0.0117\) & \(0.0019\) & \(0.0095\) & \(0.0086\) & \(0.0094\) & \(0.0104\) & \(0.0018\) & \(0.0081\) & \(0.0076\) & \(0.0068\) \\
\(\mathrm{FATT}\) & \(0.0122\) & \(0.0019\) & \(0.0104\) & \(0.0096\) & \(0.0103\) & \(0.0113\) & \(0.0017\) & \(0.0093\) & \(0.0091\) & \(0.0083\) \\
\(\mathrm{FATC}\) & \(0.0116\) & \(0.0020\) & \(0.0093\) & \(0.0084\) & \(0.0092\) & \(0.0102\) & \(0.0018\) & \(0.0078\) & \(0.0073\) & \(0.0064\) \\
\emph{Affluent} & \(0.0109\) & \(0.0030\) & \(0.0074\) & \(0.0064\) & \(0.0073\) & \(0.0099\) & \(0.0029\) & \(0.0063\) & \(0.0058\) & \(0.0044\) \\
\emph{Comfortable} & \(0.0146\) & \(0.0035\) & \(0.0088\) & \(0.0102\) & \(0.0100\) & \(0.0136\) & \(0.0033\) & \(0.0075\) & \(0.0099\) & \(0.0065\) \\
\emph{Adversity} & \(0.0107\) & \(0.0030\) & \(0.0062\) & \(0.0079\) & \(0.0074\) & \(0.0089\) & \(0.0030\) & \(0.0047\) & \(0.0064\) & \(0.0036\) \\
        \bottomrule
    \end{tabular}
\end{table}

\begin{figure}[!htb]
    \centering
    \includegraphics[width=\textwidth]{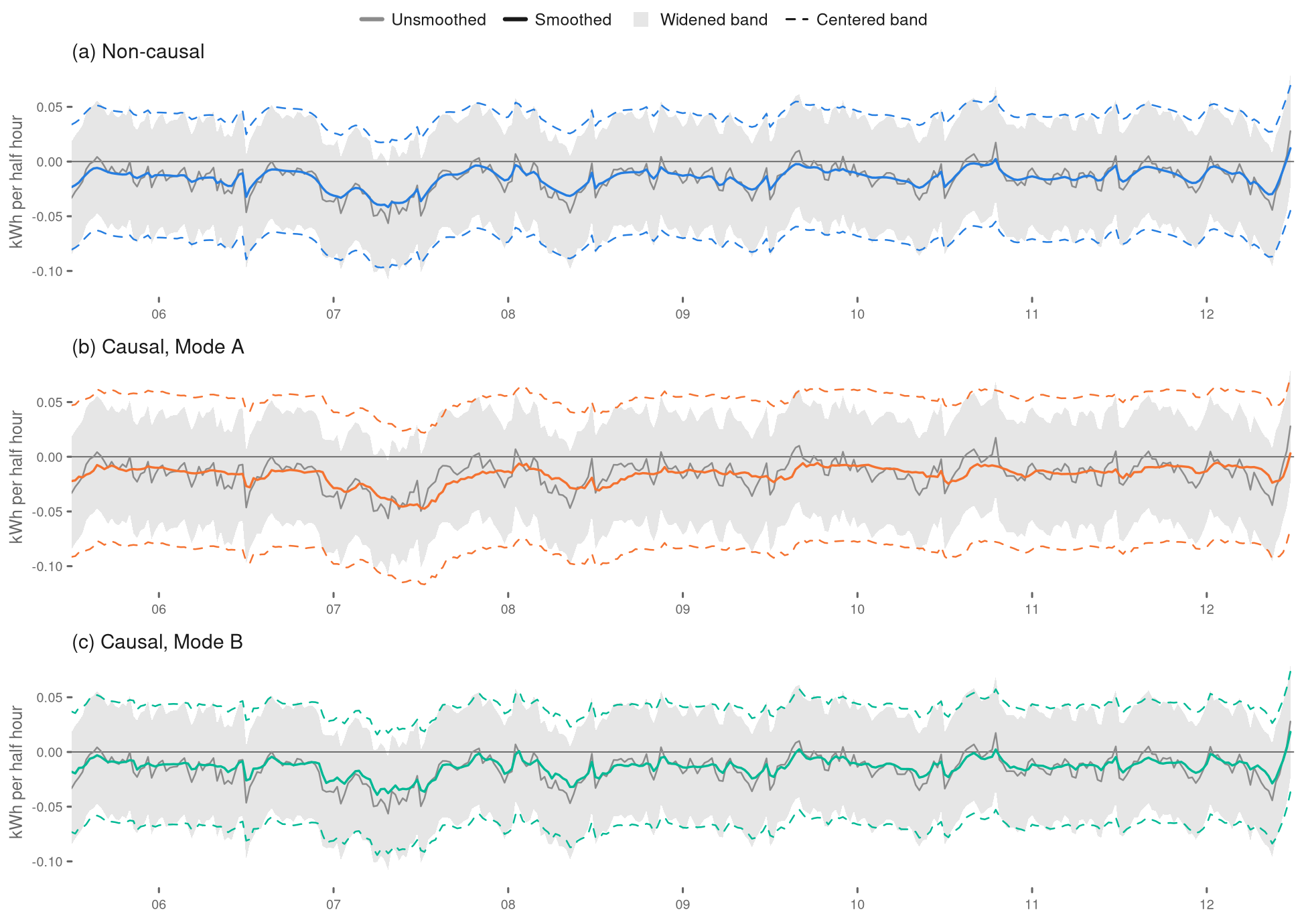}
    \caption{Estimated \(\mathrm{FATE}\) from 6 to 12 December 2013, in kWh per half hour, smoothed by the non-causal wavelet (a) and by the causal wavelet in Mode A (b) and in Mode B (c), for \(N=5,095\) households.
    The shaded area is the widened \(95\%\) simultaneous confidence band, the dashed lines are the limits of the centered band and the gray curve is the unsmoothed estimate.}
    \label{fig:lcl-bands}
\end{figure}

The centered and widened bands of Section \ref{sec-bootstrap-ic} are compared in Table \ref{tab:lcl-width} and, for the week of Figure \ref{fig:lcl-week}, in Figure \ref{fig:lcl-bands}.
For every estimand and version, the smoothed curve remains inside the unsmoothed band, so that the widened band coincides with it.
The centered bands, calibrated on deviations measured from the reported curve, are between 4\% and 35\% wider.
They are narrowest in Mode B and widest in Mode A, whose curve also lies farthest from the unsmoothed estimate on average after \(t_s\).
The inequality \(q_k\geq q_{0,k}\), expected in large samples, thus holds in all cases.
In this application, the centered band therefore follows the shape of the reported curve at the price of a larger width, whereas the widened band keeps the width of the unsmoothed one and requires no condition on the smoothed curve.

\begin{table}[!htb]
    \centering
    \footnotesize
    \caption{Width of the \(95\%\) simultaneous confidence bands over 2013 and average absolute difference between each smoothed curve and the unsmoothed estimate after \(t_s\), in kWh per half hour, for \(N=5,095\) households.
    The width of these bands is constant over time, and the widened band of every version coincides with the unsmoothed band.
    The versions are the non-causal wavelet (NC) and the causal wavelet in Mode A (A) and in Mode B (B).}
    \label{tab:lcl-width}
    \begin{tabular}{@{}lccccccc@{}}
        \toprule
         & Unsmoothed & \multicolumn{3}{c}{Centered width} & \multicolumn{3}{c}{Difference} \\
        \cmidrule(lr){3-5}\cmidrule(l){6-8}
        Estimand & and widened & NC & A & B & NC & A & B \\
        \midrule
\(\mathrm{FATE}\) & \(0.103\) & \(0.114\) & \(0.139\) & \(0.110\) & \(0.0042\) & \(0.0063\) & \(0.0046\) \\
\(\mathrm{FATT}\) & \(0.096\) & \(0.110\) & \(0.126\) & \(0.104\) & \(0.0042\) & \(0.0053\) & \(0.0037\) \\
\(\mathrm{FATC}\) & \(0.107\) & \(0.120\) & \(0.144\) & \(0.114\) & \(0.0044\) & \(0.0067\) & \(0.0048\) \\
\emph{Affluent} & \(0.177\) & \(0.200\) & \(0.222\) & \(0.197\) & \(0.0074\) & \(0.0096\) & \(0.0084\) \\
\emph{Comfortable} & \(0.186\) & \(0.223\) & \(0.237\) & \(0.193\) & \(0.0077\) & \(0.0087\) & \(0.0076\) \\
\emph{Adversity} & \(0.168\) & \(0.206\) & \(0.210\) & \(0.197\) & \(0.0079\) & \(0.0089\) & \(0.0079\) \\
        \bottomrule
    \end{tabular}
\end{table}

\end{document}